\documentclass[aps,prd,twocolumn,10pt,superscriptaddress,nofootinbib,floatfix]{revtex4-2}

\usepackage[utf8]{inputenc}
\usepackage[T1]{fontenc}
\usepackage{amsmath,amssymb,bm}
\usepackage{graphicx}
\usepackage{booktabs}
\usepackage{xcolor}
\usepackage{hyperref}
\usepackage{array}
\usepackage{placeins}

\definecolor{linkblue}{HTML}{2B7CB3}
\hypersetup{
  colorlinks=true,
  linkcolor=linkblue,
  citecolor=linkblue,
  urlcolor=linkblue,
}

\newcommand{\Mc}{\mathcal{M}_c}
\newcommand{\Msun}{M_\odot}
\newcommand{\Tobs}{T_{\mathrm{obs}}}
\newcommand{\tpre}{t_{\mathrm{pre}}}
\newcommand{\Fstat}{\mathcal{F}}
\newcommand{\heron}{\textsc{Heron}}
\newcommand{\bbhx}{\textsc{bbhx}}
\newcommand{\gbgpu}{\textsc{gbgpu}}
\newcommand{\eryn}{\textsc{Eryn}}
\newcommand{\topic}[1]{%
  \par\medskip\noindent{\color{linkblue!80!black}\textbf{\textit{#1.}}}\enspace\ignorespaces%
}

\begin{document}

\title{LISA as a continuous early-warning instrument for massive black-hole binary mergers}

\author{Argyro Sasli}
\affiliation{School of Physics and Astronomy, University of Minnesota, Minneapolis, MN 55455, USA}

\author{Nikolaos Karnesis}
\affiliation{Research Center for Astronomy and Applied Mathematics, Academy of Athens, Soranou Efessiou 4, 11527 Athens, Greece}
\affiliation{Department of Physics, Aristotle University of Thessaloniki, 54124 Thessaloniki, Greece}

\author{Michael L. Katz}
\affiliation{Jet Propulsion Laboratory, California Institute of Technology, Pasadena, CA 91109, USA}

\author{Minas Karamanis}
\affiliation{Physics Department, University of California, Berkeley, and Lawrence Berkeley National Laboratory, Berkeley, CA 94720, USA}

\author{K. E. Saavik Ford}
\affiliation{Center for Computational Astrophysics, Flatiron Institute, 162 5th Ave, New York, NY 10010, USA}
\affiliation{Department of Science, BMCC, City University of New York, New York, NY 10007, USA}

\author{Barry McKernan}
\affiliation{Center for Computational Astrophysics, Flatiron Institute, 162 5th Ave, New York, NY 10010, USA}
\affiliation{Department of Science, BMCC, City University of New York, New York, NY 10007, USA}

\author{Michael W. Coughlin}
\affiliation{School of Physics and Astronomy, University of Minnesota, Minneapolis, MN 55455, USA}

\author{Vuk Mandic}
\affiliation{School of Physics and Astronomy, University of Minnesota, Minneapolis, MN 55455, USA}

\author{Nikolaos Stergioulas}
\affiliation{Department of Physics, Aristotle University of Thessaloniki, 54124 Thessaloniki, Greece}

\date{\today}

\begin{abstract}
The Laser Interferometer Space Antenna will observe massive black-hole binaries for days to weeks before merger, opening a window for early electromagnetic follow-up. We present \heron{}, a framework that combines machine learning and Bayesian inference for rapid pre-merger detection and sky localization in the presence of overlapping Galactic signals. A blind matched-filter search coupled with a normalizing flow provides initial posterior estimates in seconds, without prior foreground subtraction. After removing resolved Galactic binaries, \heron{} refines these estimates using a Markov chain Monte Carlo sampler that exploits the symmetries of the LISA response to explore multiple sky solutions. On a \emph{Sangria}-like benchmark, posterior refinement takes approximately 10~minutes on a single GPU, with the $90\%$ credible sky area decreasing from $48.9\,\mathrm{deg}^2$ at 24~hours before merger to $9.9\,\mathrm{deg}^2$ at 6~hours. The inferred sky area six hours before merger is comparable to the field of view of the Vera C.\ Rubin Observatory, highlighting the potential of \heron{} to guide early optical and X-ray counterpart searches with Rubin, the Argus Array, and NewAthena.
\end{abstract}

\maketitle

% ============================================================================
\section{Introduction}
\label{sec:intro}
% ============================================================================

The Laser Interferometer Space Antenna (LISA) will survey the $0.1\text{--}100\ \mathrm{mHz}$ gravitational-wave sky, where merging massive black-hole binaries (MBHBs) with total masses $M \sim 10^{4}\text{--}10^{7}\ \Msun$ reach signal-to-noise ratios (SNRs) of hundreds to thousands and remain in band for days to weeks before coalescence~\cite{LISA2017,Colpi2024LISA}. If a merging binary can be detected and localized before coalescence, wide-field optical, radio, and X-ray facilities (such as the Vera C.\ Rubin Observatory, the Argus Array, the Square Kilometre Array, and NewAthena) can monitor the host galaxy prior to and during merger~\cite{Mangiagli2020,Mangiagli2022,Piro2023}.

Delivering reliable pre-merger alerts faces three coupled data-analysis obstacles~\cite{Marsat2021,Mangiagli2020}. First, every LISA data stream contains $\sim 3 \times 10^{7}$ Galactic white-dwarf binaries, or ultra-compact binaries (UCBs). The unresolved majority forms a smooth confusion background below $\sim 3\ \mathrm{mHz}$, while thousands of bright systems appear as loud, narrow-band spectral lines that overlap any inspiraling MBHB and bias parameter estimation if left unmodeled. Second, 11-dimensional Bayesian inference on an MBHB is expensive when repeated as the data accumulate. Third, before merger the sky posterior frequently splits across up to eight discrete modes reflecting the symmetries of the LISA antenna response~\cite{Marsat2021}, causing local samplers to miss posterior mass or converge slowly.

In steady-state mission operations, a global-fit analysis will jointly infer instrumental noise, Galactic binaries, and transient sources~\cite{Littenberg2023glass,Katz2024,Strub2024,Deng2025}. Prototype global fits on one year of simulated \emph{Sangria} data require several days on thousands of CPUs or multiple data-center GPUs~\cite{Littenberg2023glass,Katz2024}. Low-latency MBHB analyses have also been explored through staged spectral-whitening searches with heterodyned likelihoods~\cite{Cornish2022lowlat} and adapted ground-based pre-merger pipelines~\cite{CabournDavies2024}. Separately, simulation-based inference (SBI) with normalizing flows~\cite{Green2021,Dax2021,Dax2023is,dax2023dingobns} has attracted rapid interest across LISA source classes: for Galactic binaries via density-estimation proposals~\cite{Korsakova2024}, online-trained reversible-jump proposals~\cite{Sasli2026RJMCMC}, and multi-source amortized networks~\cite{Delmond2026,Sartor2026,Houba2026}, as well as for MBHBs in pre-merger TianQin-like configurations~\cite{Zhang2026tianqin} and clean-noise LISA settings~\cite{dingo_lisa2026}.

In this work, we present \heron{}, a four-stage hybrid pipeline for early warning of MBHB mergers using one-month segments of LISA data. The pipeline combines the computational efficiency of machine learning with the precision of physics-based inference. Machine learning enables rapid source detection across multiple frequency bands, narrow-band UCB frequency estimation, and amortized inference of MBHB parameters. These components are complemented by a blind, GPU-accelerated matched-filter search, analytical foreground subtraction using the $\Fstat$-statistic, and parallel-tempered Bayesian sampling in the LISA constellation frame. In all pre-merger benchmarks, we truncate the waveforms at the end of the observation ($\Tobs < t_c$) and initialize the pipeline directly from the data, without prior knowledge of the injected source parameters.

The paper is structured as follows. Section~\ref{sec:data_model} defines the simulated data stream, waveform conventions, and noise model. Section~\ref{sec:pipeline} details all four stages of \heron{}. Section~\ref{sec:results} reports independent test metrics and end-to-end pre-merger tests. Section~\ref{sec:advance_warning} discusses the electromagnetic follow-up science enabled by advance warning and the mass--brightness trade-off. Section~\ref{sec:discussion} discusses modeling limitations, future extensions, and conclusions. Throughout Secs.~\ref{sec:data_model}--\ref{sec:pipeline}, the opening paragraph of each section provides a self-sufficient qualitative summary for readers wishing to skip the mathematical details.

% ============================================================================
\section{Data Model and Signal Conventions}
\label{sec:data_model}
% ============================================================================

We work with one month of simulated LISA observations containing a single inspiraling MBHB, a population of Galactic UCBs, and stationary Gaussian instrumental noise. The data are represented in the noise-orthogonal first-generation time-delay interferometry (TDI) channels $A$ and $E$ under an equal-armlength orbit model with known instrumental and Galactic-confusion power spectral densities (PSDs). Every MBHB signal is truncated strictly at the end of the observation window so that coalescence always occurs after the data end ($t_c > \Tobs$).

\topic{Waveforms and orbital response}
We assume an equal-armlength LISA constellation with arm length $L = 2.5 \times 10^{9}\ \mathrm{m}$ and first-generation TDI combinations
\begin{equation}
    A = (Z - X)/\sqrt{2} 
\end{equation}   
and
\begin{equation}
    E = (X - 2Y + Z)/\sqrt{6}.
\end{equation}
We omit the noise-dominated $T$ channel, which carries negligible SNR in the millihertz band. MBHB waveforms are generated in the frequency domain with \bbhx{}~\cite{Katz2020BBHx,Katz2022BBHx} using the aligned-spin \textsc{IMRPhenomD} model~\cite{Khan2016} restricted to the dominant $(\ell, m) = (2, 2)$ mode and the fast analytic LISA orbital response~\cite{Marsat2021}. Every MBHB template is evaluated strictly\footnote{We zero all signal power after $\Tobs$.} on the pre-merger observation interval $[0, \Tobs]$, with coalescence time
\begin{equation}
  t_c = \Tobs + \tpre > \Tobs,
  \label{eq:tpre_def}
\end{equation}
where $\tpre$ is the remaining time until merger. Galactic binary waveforms are generated with \gbgpu{}~\cite{Katz2022GBGPU}. Source sky coordinates $(\lambda, \beta)$ are defined in the solar-system barycenter (SSB) ecliptic frame.

\topic{Noise model and data stream}
Under identical, stationary, and uncorrelated noise across the six interferometric links, $A$ and $E$ are noise-orthogonal with identical one-sided instrumental PSD $S_n(f)$, given by the LISA Science Requirements Document~\cite{SciRD2018} model with acceleration noise
\begin{equation}
    \sqrt{S_a} = 3 \times 10^{-15}\ \mathrm{m\,s^{-2}\,Hz^{-1/2}}
\end{equation}
and optical metrology noise
\begin{equation}
    \sqrt{S_I} = 15\ \mathrm{pm\,Hz^{-1/2}}.
\end{equation}
In the frequency domain, the data stream in channel $c \in \{A, E\}$ is
\begin{equation}
  \begin{aligned}
    \tilde{d}_c(f) &= \tilde{h}^{\mathrm{MBHB}}_c(f)
                    + \sum_{j=1}^{N_{\mathrm{res}}} \tilde{h}^{\mathrm{UCB}}_{c,j}(f) \\
                   &\quad + \tilde{n}^{\mathrm{conf}}_c(f)
                    + \tilde{n}^{\mathrm{instr}}_c(f),
  \end{aligned}
  \label{eq:data_model}
\end{equation}
where the sum runs over $N_{\mathrm{res}}$ individually resolvable Galactic binaries, $\tilde{n}^{\mathrm{instr}}_c$ is Gaussian instrumental noise with PSD $S_n(f)$, and $\tilde{n}^{\mathrm{conf}}_c$ is the unresolved Galactic confusion foreground. Over a single month the unresolved foreground is approximately stationary and Gaussian, so we represent it by the analytic confusion PSD $S_c(f)$ of Cornish and Robson~\cite{Cornish2017} (0.5-year fit, knee frequency $f_k = 1.13\ \mathrm{mHz}$), which provides a conservative upper bound on early-mission confusion noise. The total noise PSD entering likelihood evaluations and whitening is
\begin{equation}
    S_{\mathrm{tot}}(f) = S_n(f) + S_c(f).
\end{equation}
With the standard noise-weighted inner product
\begin{equation}
  \langle a | b \rangle = 4\,\Delta f \sum_{k}
  \mathrm{Re}\!\left[
    \frac{\tilde{a}(f_k)\,\tilde{b}^{*}(f_k)}{S(f_k)}
  \right],
  \label{eq:inner_prod}
\end{equation}
the optimal network SNR of a signal is
\begin{equation}
    \rho = \sqrt{\langle h_A | h_A \rangle + \langle h_E | h_E \rangle}.
\end{equation}
Relaxing the equal-arm and known-PSD assumptions is discussed in Sec.~\ref{sec:discussion}.

\topic{Frequency grids}
All stages use a common observation time of one Julian month ($\Tobs = 1\,\mathrm{yr}/12$), with different sampling intervals summarized in Table~\ref{tab:frequency_grids}. Stage~1 uses a coarser sampling interval, sufficient to cover the analysis band of $0.1$--$10\,\mathrm{mHz}$, while Stages~2--4 operate directly in the frequency domain. During full-pipeline inference, $\tilde{d}_A(f)$ is mapped directly onto the Stage~1 input Fourier grid, preserving the full-duration frequency spacing $\Delta f = 1/\Tobs$.

\begin{table}[tbp]
\caption{Sampling parameters and Fourier grids used in \heron{}.}
\label{tab:frequency_grids}
\begin{ruledtabular}
\begin{tabular}{lcc}
Parameter & Stage~1 input & Stages~2--4\footnote{Reference sampling parameters for the frequency-domain analysis.} \\
\hline
Observation time $\Tobs$ [s] & $2\,629\,800$ & $2\,629\,800$ \\
Sampling interval [s] & $15$ ($\Delta t_{\mathrm{spec}}$) & $1$ ($\Delta t$) \\
Time samples & $175\,320$ & $2\,629\,800$ \\
Nyquist frequency [mHz] & $33.3$ & $500$ \\
Fourier spacing $\Delta f$ [nHz] & $380.26$ & $380.26$ \\
\end{tabular}
\end{ruledtabular}
\end{table}

\begin{figure*}[tbp]
\centering
\includegraphics[width=\textwidth]{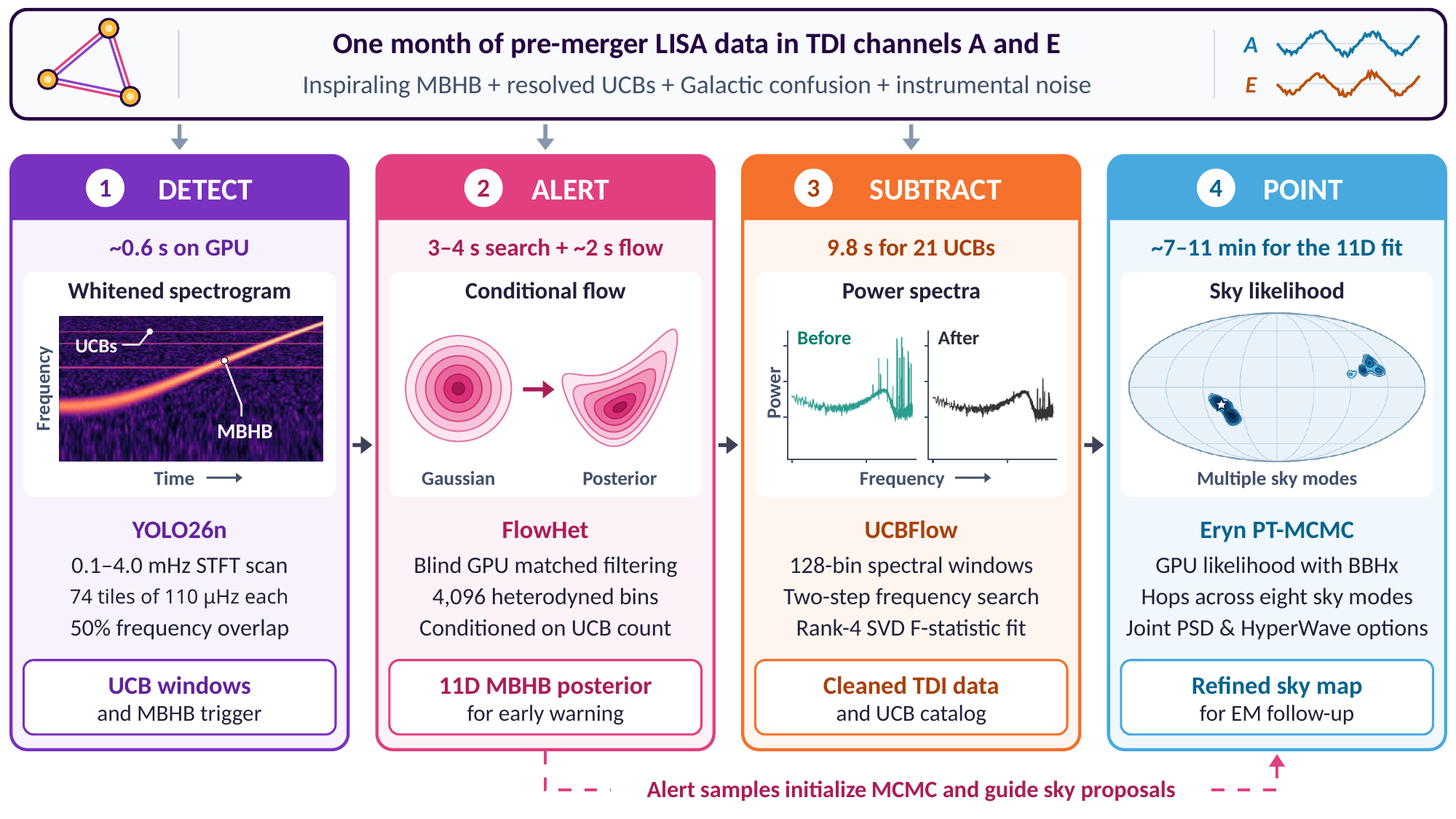}
\caption{Architecture of the four-stage \heron{} pre-merger pipeline, delivering detection, foreground subtraction, and Bayesian inference in $\sim 10$~min on one GPU.}
\label{fig:pipeline}
\end{figure*}

% ============================================================================
\section{The HERON Pipeline}
\label{sec:pipeline}
% ============================================================================

The \heron{} pipeline converts one month of TDI data into a pre-merger alert and a converged Bayesian posterior through four sequential stages (Fig.~\ref{fig:pipeline}). Stage~1 scans narrow-band spectrograms to flag an inspiraling MBHB and list the approximate frequencies of bright Galactic binaries. Stage~2 runs a blind GPU matched-filter search on the unsubtracted data to obtain a trial waveform, compresses the data by heterodyning against that reference, and evaluates a calibrated 11-dimensional MBHB posterior in seconds. Stage~3 refines each detected Galactic binary frequency with a small normalizing flow and subtracts it analytically with a linear $\Fstat$-statistic fit. Stage~4 then runs parallel-tempered MCMC on the cleaned data in the LISA constellation frame, using the Stage-2 posterior strictly for bias-free chain initialization and Metropolis--Hastings proposals (never as a prior).

% ----------------------------------------------------------------------------
\subsection{Stage 1: Time--Frequency Source Detection}
\label{sec:stage1}

The goal of Stage~1 is to decide whether an inspiraling MBHB is present and to locate the approximate frequencies of all resolvable Galactic binaries without evaluating dense template banks across the full LISA band. Converting one month of whitened $A$-channel data into overlapping narrow-band time--frequency spectrograms separates the two populations visually: Galactic binaries trace straight horizontal lines at constant frequency, while an inspiraling MBHB traces a rising chirp track. A lightweight object detector, \textsc{YOLO26n}~\cite{Redmon2016,Jocher2023}, scans the full $0.1\text{--}4.0\ \mathrm{mHz}$ band in under $0.1\ \mathrm{s}$ of network inference and returns both the MBHB flag and a list of Galactic binary center frequencies.

\topic{Spectrogram construction}
Over one month, a Galactic white-dwarf binary evolves by $\dot{f}\,\Tobs \ll 1\ \mu\mathrm{Hz}$, well below the spectrogram frequency resolution, so each resolved UCB appears as a horizontal line spanning the full month. An inspiraling MBHB sweeps upward in frequency following the leading-order chirp relation
\begin{equation}
  f(t) = \frac{1}{\pi}\left[\frac{5}{256\,(t_c - t)}\right]^{3/8}
         \left(\frac{G\Mc}{c^3}\right)^{-5/8},
  \label{eq:newtonian_chirp}
\end{equation}
where
\begin{equation}
    \Mc = \frac{(m_1 m_2)^{3/5}}{(m_1 + m_2)^{1/5}}
\end{equation}
is the detector-frame chirp mass, producing a sloped or nearly vertical rising track across each tile it crosses.

To form the spectrograms, we inverse-FFT $\tilde{d}_A(f)$ to the time domain, whiten via
\begin{equation}
    \tilde{d}_w(f) = \frac{\tilde{d}_A(f)}{\sqrt{S(f)}\,\Delta t_{\mathrm{spec}}}
\end{equation}
with the zero-frequency bin set to zero, and multiply by a Tukey window ($\alpha = 0.1$) to suppress edge leakage. We compute the short-time Fourier transform (STFT) with segment length $N_{\mathrm{seg}} = 16\,384$ samples\footnote{This is $\approx 2.84\ \mathrm{days}$.} and step size $512$ samples ($96.9\%$ overlap), giving an STFT frequency resolution of
\begin{equation}
    \Delta f_{\mathrm{STFT}} = (N_{\mathrm{seg}}\,\Delta t_{\mathrm{spec}})^{-1}
\approx 4.07\ \mu\mathrm{Hz}.
\end{equation}
The spectrum is divided into $110\ \mu\mathrm{Hz}$ tiles. Within each tile we take
\begin{equation}
    S_{\log} = \log_{10}(|Z| + 10^{-10})
\end{equation}
from the complex STFT amplitude $Z$, clip and linearly rescale between its 1st and 99th percentiles, flip the vertical axis so frequency increases upward, resize bilinearly to the detector input resolution, and map to RGB with \texttt{viridis}. Local whitening and per-tile percentile scaling keep the noise statistics uniform across all frequency bands.

\topic{Training and validation}
We fine-tune a pretrained \textsc{YOLO26n} detector to identify UCBs and pre-merger MBHBs in simulated LISA spectrograms. The full simulation priors, image dimensions, and training hyperparameters are summarized in Table~\ref{tab:stage1_data} (Appendix~\ref{app:training}). We train on sparsely populated tiles to stabilize bounding-box regression and assess generalization on a more crowded independent test set. For MBHBs, we construct the ground-truth bounding boxes from the chirp evolution in Eq.~(\ref{eq:newtonian_chirp}), restricting each track to the time and frequency boundaries of the tile. We disable vertical flipping during training to preserve the physical direction of the inspiral tracks.

\topic{Source detection}
At inference, we compute the full-band STFT once and scan the $0.1$--$4.0\,\mathrm{mHz}$ band using tiles with $50\%$ overlap. For each detected UCB, we estimate its frequency from the normalized vertical coordinate $y_c$ of the bounding-box center,
\begin{equation}
    f_{\mathrm{det}} = f_{\mathrm{lo}}
    + (1-y_c)(f_{\mathrm{hi}}-f_{\mathrm{lo}}),
    \label{eq:detected_frequency}
\end{equation}
where $f_{\mathrm{lo}}$ and $f_{\mathrm{hi}}$ are the lower and upper frequency boundaries of the tile. We merge detections within $4\,\mu\mathrm{Hz}$ by retaining the highest-confidence candidate. Since an inspiraling MBHB can extend across multiple frequency tiles, we require detections in at least two distinct tiles, each with a confidence score of at least $0.5$, to suppress isolated false positives. The detector processes each tile in approximately $0.9\,\mathrm{ms}$ on a single GPU.

% ----------------------------------------------------------------------------
\subsection{Stage 2: Blind Search Initialization and Amortized MBHB Inference}
\label{sec:stage2}

Once Stage~1 flags an MBHB, Stage~2 computes an 11-dimensional posterior directly from the unsubtracted foreground data in a few seconds. To compress $39\,421$ full-resolution frequency bins without aliasing away the slow orbital Doppler modulation that localizes the sky, we heterodyne the data against a trial waveform found by a blind GPU matched-filter search (never using injected parameters). A normalizing flow trained on simulated pre-merger binaries with on-the-fly Galactic foregrounds then infers the posterior through iterative sky refinement, followed by a lightweight order-preserving marginal calibration learned on a separate validation set.

\topic{Heterodyned relative binning}
Following standard relative-binning practice~\cite{Cornish2010,zackay2018relative,Cornish2021het,dax2023dingobns}, we multiply the whitened data by the unit-modulus complex conjugate of a trial waveform $\tilde{h}_{\mathrm{ref}}(f)$:
\begin{equation}
  r_c(f) = \frac{\tilde{d}_c(f)}{\sqrt{S_{\mathrm{tot}}(f)}}\,
           \frac{\tilde{h}_{\mathrm{ref}}^{*}(f)}{|\tilde{h}_{\mathrm{ref}}(f)|},
  \qquad c \in \{A, E\}.
  \label{eq:heterodyne}
\end{equation}
When the trial intrinsic parameters $(\Mc, q, \chi_1, \chi_2, t_c)$ lie within a few percent of the true binary, the rapid chirp phase cancels in $r_c(f)$ and the slowly varying residual can be averaged into $N_{\mathrm{bins}} = 4\,096$ uniform bins while retaining the phase and amplitude modulations that encode sky location and inclination.

\topic{Blind GPU search for the trial waveform}
Because Stage~1 returns spectrogram bounding boxes and not sub-percent chirp masses, a blind GPU matched-filter search runs in $\sim 3\text{--}5\ \mathrm{s}$ between Stages~1 and~2 using only the observed data $(\tilde{d}_A, \tilde{d}_E)$ and noise PSD. First, narrow-band UCB lines are notched out without touching the broadband chirp. For each TDI channel $c \in \{A,E\}$, we normalize the whitened spectral amplitude by its local running median over 257 frequency bins,
\begin{equation}
    R_{c,k} =
    \frac{a_{c,k}}
    {\underset{|j-k|\leq128}{\mathrm{median}}\,a_{c,j}},
    \qquad
    a_{c,k} =
    \frac{|\tilde{d}_c(f_k)|}
    {\sqrt{S_{\mathrm{tot}}(f_k)}}.
    \label{eq:local_spectral_ratio}
\end{equation}
We mask each frequency bin satisfying $R_{c,k}>3.8$, together with $w_{c,k}$ neighboring bins on either side, where
\begin{equation}
    w_{c,k} =
    \begin{cases}
        3,  & 3.8 < R_{c,k} \leq 8, \\
        12, & R_{c,k} > 8.
    \end{cases}
    \label{eq:adaptive_mask}
\end{equation}
To further suppress contamination from resolved Galactic binaries, we additionally mask a window of $\pm16$ frequency bins around each UCB frequency identified in Stage~1.

Second, we perform a blind matched-filter search using a coarse bank of nonspinning MBHB templates with a fixed mass ratio $q = m_2/m_1 = 0.74$. The bank spans a logarithmically spaced $36 \times 30$ grid in chirp mass, $\Mc \in [8\times10^{4},\,8\times10^{6}]\,\Msun$, and gravitational-wave frequency at the end of the observation, $f(\Tobs) \in [0.15,\,12]\,\mathrm{mHz}$. We retain only templates with $\tpre \in [0.12,\,360]\,\mathrm{h}$ and evaluate each at two antipodal sky positions. For each template, we combine the matched-filter outputs from the $A$ and $E$ channels incoherently,
\begin{equation}
    \rho_{\mathrm{inc}}^2(\tau) =
    \sum_{c\in\{A,E\}}
    \frac{
        \left|\langle d_c \mid
        h_c\,e^{-2\pi i f\tau}\rangle\right|^2
    }{
        \langle h_c \mid h_c\rangle
    },
    \label{eq:incoherent_snr}
\end{equation}
where $\tau$ denotes a common time shift and $\langle\cdot\mid\cdot\rangle$ is the complex noise-weighted inner product. We evaluate Eq.~(\ref{eq:incoherent_snr}) using batched inverse FFTs on the GPU and maximize the statistic over $|\tau|\leq6\,\mathrm{h}$. This construction removes the dependence on the overall amplitude and constant phase of each channel template, reducing the dimensionality of the search.

Third, we keep the top $8$ candidates separated by at least $0.04\ \mathrm{dex}$ in $\Mc$, evaluate each over a $12$-point Fibonacci equal-area sky grid\footnote{We do this in order to capture LISA's antenna pattern and $\pm 500\ \mathrm{s}$ R\o mer delay.}, re-score the top $32$ candidates at exact zero lag so the pre-merger cutoff $f(\Tobs)$ is self-consistent, and run three progressive local zoom refinements in $(\Mc, q, \chi_{\mathrm{eff}}, t_c, \sin\beta, \lambda)$. The resulting parameters define $\tilde{h}_{\mathrm{ref}}(f)$, evaluated at fiducial\footnote{Face-on binary at the ecliptic pole.} extrinsic angles so that $|\tilde{h}_{\mathrm{ref}}(f)|$ has no antenna nulls.

\topic{Network inputs}
We use a conditional normalizing flow, \textsc{FlowHet}, to estimate the joint posterior of the MBHB parameters from heterodyned LISA data. The network receives the real and imaginary components of the bin-averaged heterodyned channels $r_A$ and $r_E$, together with the logarithmic amplitude of the whitened reference waveform,
\begin{equation}
    a_{\mathrm{ref}}(f) =
    \log\left(1+
    \frac{|\tilde{h}_{\mathrm{ref}}(f)|}
    {\sqrt{S_{\mathrm{tot}}(f)}}\right).
\end{equation}
An auxiliary metadata vector provides the reference parameters, kernel scale, normalized count of resolved Galactic binaries ($n_{\mathrm{UCB}}/40$), and an auxiliary sky-position estimate.

\topic{Network architecture}
The encoder combines two complementary branches to capture both local and global features of the heterodyned signal. A dilated one-dimensional residual convolutional neural network (CNN) extracts features at multiple frequency scales, while a complex linear filter bank coherently integrates slowly varying phase information across the full frequency range. The resulting features are combined into a shared representation that conditions a rational-quadratic neural spline flow over the 11 MBHB parameters,
\begin{equation}
\begin{aligned}
\boldsymbol{\theta}_{\mathrm{MBHB}} =
\bigl(&\Mc,\,q,\,\chi_1,\,\chi_2,\,
\log_{10}D_L,\,\cos\iota,\\
&\sin\beta,\,\lambda,\,\psi,\,\phi_0,\,\tpre\bigr),
\end{aligned}
\label{eq:mbhb_params}
\end{equation}
where $q=m_2/m_1\in(0,1]$. An auxiliary two-dimensional normalizing flow estimates the sky-position posterior and provides additional supervision to the shared encoder. The complete layer dimensions and parameter counts are listed in Table~\ref{tab:flowhet_architecture} (Appendix~\ref{app:training}).

\topic{Training strategy}
We train \textsc{FlowHet} using neural posterior estimation~\cite{Dax2021}. The network predicts $\Mc$, $q$, and $\tpre$ as residuals relative to their reference values, while estimating the remaining parameters directly. To prevent the network from relying on the reference spins, we draw $\chi_{1,\mathrm{ref}}$ and $\chi_{2,\mathrm{ref}}$ independently of the injected spins from $\mathcal{U}[-0.99,0.99]$. As shown in Appendix~\ref{app:heterodyne}, the heterodyned representation retains more than $99.8\%$ of the matched-filter SNR even for the order-unity spin mismatches considered here.

The simulation priors, dataset splits, and training schedule are listed in Table~\ref{tab:stage2_data} (Appendix~\ref{app:training}). During training, we generate stationary Gaussian noise and synthetic Galactic foregrounds on the fly for each mini-batch using the precomputed UCB bin responses.

\topic{Iterative sky refinement}
To improve sky localization across the celestial sphere, we adopt an iterative refinement scheme based on sky-GNPE~\cite{Dax2021gnpe}. During training, the metadata includes a perturbed estimate of the true sky position, with an uncertainty scale $\sigma_{\mathrm{sky}}$ drawn from a log-uniform ladder. For $20\%$ of the training samples, we adopt an uninformative sky estimate with $\sigma_{\mathrm{sky}}=\sigma_{\max}$.

At inference, we initialize the network with $\sigma_{\mathrm{sky}}=\sigma_{\max}$ and perform two successive refinement steps. At each step, we recenter the sky estimate on the circular median of the preceding posterior and update its uncertainty to $1.6$ times the corresponding spread. In the final step, we average over $K_{\mathrm{pose}}=8$ sky-position estimates, drawing $4\,000$ posterior samples per estimate.

\topic{Training schedule}
We train \textsc{FlowHet} in three cosine-annealed phases (Table~\ref{tab:stage2_data}, Appendix~\ref{app:training}): (i)~initial training across the full pre-merger dataset; (ii)~low-learning-rate refinement initialized from the best sky-localization checkpoint; and (iii)~wide-mass-ratio, wide-spin fine-tuning on ridge-compensated pre-merger samples. In the final phase, the reference mass ratio and spins are drawn independently of the injected source with an enlarged reference perturbation scale so that \textsc{FlowHet} infers the mass ratio directly from the heterodyned signal rather than echoing the initial search estimate.

\topic{Post-hoc marginal calibration}
When the reference lies within the training kernel, residual parameterization can still exhibit a mild systematic pull toward the reference value (the amortization floor discussed in Appendix~\ref{app:heterodyne}). On an independent calibration set of $N_{\mathrm{cal}} = 500$ injections, we record for each parameter $p$ the empirical CDF $g_p$ of the true parameter's rank within the raw Stage-2 posterior. Given raw samples $\{x^{(i)}_p\}_{i=1}^{N}$ with empirical CDF $\hat{F}_p$, calibrated samples follow from the monotonic map
\begin{equation}
  x'^{(i)}_p = \hat{F}_p^{-1}\!\left(g_p^{-1}\!\left(\hat{F}_p(x^{(i)}_p)\right)\right),
  \label{eq:recal}
\end{equation}
which preserves rank order (and therefore all joint correlations) along every coordinate. The map $g_p$ is fit once on the $500$-event calibration split and evaluated on a disjoint $500$-event test split.

% ----------------------------------------------------------------------------
\subsection{Stage 3: Galactic Binary Characterization and Subtraction}
\label{sec:stage3}

Resolved Galactic binaries sit as loud, narrow-band spectral lines on top of the broadband MBHB inspiral and violate the stationary-noise assumption of Stage~4 if left unsubtracted. Over a single month, LISA covers only one-twelfth of its heliocentric orbit, leaving strong degeneracies among a UCB's amplitude, inclination, polarization, phase, and sky position so that naive point-estimate subtraction leaves large residuals. Stage~3 avoids this bottleneck by splitting the task in two: a lightweight normalizing flow (\textsc{UCBFlow}) refines each Stage-1 frequency estimate to sub-bin precision in milliseconds, and an exact linear least-squares ($\Fstat$-statistic) projection removes all four extrinsic amplitude--phase combinations in closed form.

\topic{Linear structure of the UCB response}
As in classical $\Fstat$-statistic searches~\cite{Jaranowski1998,Cornish2007}, once the frequency $f_0$ and sky position $(\lambda, \beta)$ are fixed, the TDI waveform in channel $c \in \{A, E\}$ is linear in four combinations of the extrinsic parameters $(\mathcal{A}, \iota, \psi, \phi_0)$:
\begin{equation}
  \tilde{h}_c(f; \boldsymbol{\theta}) =
  \sum_{k=1}^{4} a_k(\mathcal{A}, \iota, \psi, \phi_0)\,
  \tilde{h}_{c,k}(f; f_0, \lambda, \beta).
  \label{eq:fstat_linear}
\end{equation}
Minimizing the noise-weighted residual over $\{a_k\}$ is an exact linear projection, reducing the nonlinear problem almost entirely to locating $f_0$ to a fraction of a Fourier bin ($\Delta f = 380.3\ \mathrm{nHz}$).

\topic{Narrow-band normalizing flow}
Around each Stage-1 center bin $c_{\mathrm{bin}}$, we extract a narrow $W = 128$-bin window\footnote{It corresponds to $48.7\ \mu\mathrm{Hz}$.} from both whitened channels,
\begin{equation}
  \tilde{d}_{w,c}(f_k) = \frac{\tilde{d}_c(f_k)}{\sqrt{S_n(f_k)}},
\end{equation}
normalized by the whitened bin noise standard deviation (Table~\ref{tab:stage3_ucb}). From this window, \textsc{UCBFlow} estimates the seven-dimensional posterior over
\begin{equation}
  \boldsymbol{\theta}_{\mathrm{UCB}} =
  \bigl(\log_{10}\mathcal{A},\, \delta f_{\mathrm{bins}},\, \phi_0,\,
        \cos\iota,\, \psi,\, \lambda,\, \sin\beta\bigr),
  \label{eq:ucb_params}
\end{equation}
where
\begin{equation}
  \delta f_{\mathrm{bins}} = f_0/\Delta f - c_{\mathrm{bin}}
\end{equation}
and
\begin{equation}
  \log_{10}(\dot{f}/\mathrm{Hz\,s^{-1}}) = -16.5
\end{equation}
is fixed because $\dot{f}\,\Tobs^2 \ll 1$ over one month renders $\dot{f}$ unmeasurable.

We train \textsc{UCBFlow}---a compact 1D CNN encoder coupled to a rational-quadratic neural spline flow---on simulated signal-only \gbgpu{} windows spanning the millihertz UCB band with random centering jitter around the Stage-1 bin estimate. For more details about the priors, architecture dimensions, and training hyperparameters, the reader is referred to Table~\ref{tab:stage3_ucb} in Appendix~\ref{app:training}. To make the flow robust in crowded frequency bands without knowing the exact confusion level, each training mini-batch adds on the fly stationary instrumental noise, randomly rescaled Galactic confusion noise, and randomly shifted neighboring binaries.

\topic{Closed-form linear subtraction}
For each detected UCB, we draw 64 posterior samples from \textsc{UCBFlow} to estimate the mean frequency offset $\hat{\delta f}$ and sky position $(\hat{\lambda},\sin\hat{\beta})$. Keeping the sky position fixed, we refine the frequency through a two-stage grid search. The coarse search evaluates 13 uniformly spaced points within $\pm 1.5$ frequency bins of $\hat{\delta f}$, with a spacing of $0.25$ bins. We then evaluate a finer grid of 13 points within $\pm 0.15$ bins of the coarse optimum, reducing the frequency spacing to $0.025$ bins ($9.5\,\mathrm{nHz}$).

At each trial frequency $f_{\mathrm{trial}}$, we generate $K=16$ whitened \gbgpu{} templates by randomly sampling the extrinsic parameters $(\phi_0,\cos\iota,\psi)$. For each TDI channel $c\in\{A,E\}$, we assemble these templates into a matrix $\mathbf{B}_c\in\mathbb{C}^{K\times W}$, where $W$ is the number of frequency bins in the analysis window.

Exploiting the linear decomposition in Eq.~(\ref{eq:fstat_linear}), we construct an orthonormal basis for the signal subspace using singular value decomposition (SVD). The four leading right singular vectors of $\mathbf{B}_c$ form the columns of $\mathbf{U}_c\in\mathbb{C}^{W\times 4}$. The best-fitting waveform is then obtained by projecting the whitened data onto this subspace,
\begin{equation}
  \hat{\mathbf{h}}_c(f_{\mathrm{trial}})
  = \mathbf{U}_c\mathbf{U}_c^{\dagger}\mathbf{d}_c.
  \label{eq:svd_proj}
\end{equation}
We perform the projection independently in each channel to reduce the impact of sky-position uncertainties on the recovered amplitudes. At each refinement step, we select the frequency that minimizes the total residual power,
\begin{equation}
  \hat{f} =
  \underset{f_{\mathrm{trial}}}{\operatorname{arg\,min}}
  \sum_{c\in\{A,E\}}
  \left\|
    \mathbf{d}_c -
    \hat{\mathbf{h}}_c(f_{\mathrm{trial}})
  \right\|_2^2.
  \label{eq:ucb_frequency_refinement}
\end{equation}
Finally, we subtract the reconstructed waveforms at $\hat{f}$ from the corresponding frequency windows of the full-band data.

% ----------------------------------------------------------------------------
\subsection{Stage 4: Flow-Seeded Bayesian Refinement and Multimodal Sky Recovery}
\label{sec:stage4}

Once Stage~3 cleans the resolved Galactic binaries, Stage~4 runs exact 11-dimensional Bayesian inference on the $0.1\text{--}4.0\ \mathrm{mHz}$ data using parallel-tempered MCMC (\eryn{}~\cite{Karnesis2023eryn}) with GPU-accelerated \bbhx{} likelihoods. To avoid the curved time--sky degeneracy caused by LISA's orbital R\o mer delay and to sample all degenerate sky islands faithfully, the sampler works in the LISA constellation frame with explicit reversible eight-mode sky-hopping proposals~\cite{Marsat2021}. Stage-2 draws enter only as bias-free chain initializations and Metropolis--Hastings proposals, never as a prior, and chains terminate only after quantitative autocorrelation and split-$\hat{R}$ convergence criteria are met.

\topic{Likelihood and LISA-frame coordinates}
Our baseline likelihood is the Gaussian Whittle log-likelihood
\begin{equation}
  \ln \mathcal{L}(\boldsymbol{\theta}) =
  -\frac{1}{2}\sum_{c \in \{A, E\}}
  \langle d_c - h_c(\boldsymbol{\theta}) \,|\, d_c - h_c(\boldsymbol{\theta}) \rangle,
  \label{eq:whittle}
\end{equation}
using $S_{\mathrm{tot}}(f) = S_n(f) + S_c(f)$ on foreground-cleaned data (or $S_n(f)$ on noise-only data). To test sensitivity to noise-model uncertainty without assuming a pre-existing global-fit PSD, Stage~4 also supports joint 13-dimensional inference over the 11 binary parameters plus the two LISA instrumental noise amplitudes $(\log_{10} S_a, \log_{10} S_I)$ by including the exact frequency-dependent Whittle normalization $-2\sum_k \ln S_{\mathrm{tot}}(f_k; S_a, S_I)$ in Eq.~(\ref{eq:whittle}). To guard against unsubtracted Galactic lines or localized non-Gaussian transients without fixing a global outlier scale, Stage~4 additionally implements the per-channel, per-band adaptive generalized-hyperbolic (\textsc{HyperWave}) log-likelihood~\cite{Sasli:2023mxr,Karnesis:2024pxh,Sasli:2026pds} across $M = 4$ contiguous log-spaced bands $\mathcal{B}_{c,m}$ spanning $0.1\text{--}4.0\,\mathrm{mHz}$ per channel ($c \in \{A, E\}$):
\begin{equation}
  \begin{aligned}
    \ln \mathcal{L}_{\mathrm{H}}
    &= \sum_{c, m} N_{c,m} \ln\!\left[\frac{\alpha_{c,m}^2}{2\pi(1 + \alpha_{c,m}\delta_{c,m})}\right] \\
    &\quad - \sum_{c, m} \sum_{k \in \mathcal{B}_{c,m}}
      \frac{\alpha_{c,m}\,z_{c,k}(\boldsymbol{\theta})}
           {\sqrt{\delta_{c,m}^2 + z_{c,k}(\boldsymbol{\theta})} + \delta_{c,m}},
  \end{aligned}
  \label{eq:hyperbolic}
\end{equation}
where $z_{c,k}(\boldsymbol{\theta}) = 4\Delta f\,|\tilde{d}_c(f_k) - \tilde{h}_c(f_k; \boldsymbol{\theta})|^2 / S_{\mathrm{tot}}(f_k)$, and all $16$ noise-shape parameters $(\alpha_{c,m}, \delta_{c,m})$ are sampled jointly alongside the $11$ binary parameters in 27-dimensional parallel-tempered \eryn{} MCMC under uniform priors (Table~\ref{tab:stage4_config} and Appendix~\ref{app:sky_and_hyp}). In each block, $\alpha_{c,m}, \delta_{c,m} \to \infty$ at fixed $\sigma^2 = \delta_{c,m}/\alpha_{c,m} = 1$ smoothly recovers Eq.~(\ref{eq:whittle}), while non-Gaussian outliers drive heavy tails strictly within the contaminated channel and band.

Sampling directly in SSB coordinates couples $t_c$ tightly to $(\lambda, \beta)$ through the $\sim 500\ \mathrm{s}$ R\o mer delay across LISA's orbit. We instead sample in the LISA constellation frame $(t_L, \sin\beta_L, \lambda_L, \psi_L)$ at coalescence, map each point back to SSB coordinates inside the likelihood, and include the exact log-Jacobian
\begin{equation}
  \ln\left|\frac{\mathrm{d}t_{\mathrm{SSB}}}{\mathrm{d}t_L}\right|
  = -\ln\left|1 + \Omega \frac{R}{c}\cos\beta\sin(\Omega t_{\mathrm{SSB}} - \lambda)\right|,
  \label{eq:lisa_jac}
\end{equation}
with $R = 1\ \mathrm{AU}$ and $\Omega = 2\pi/\mathrm{yr}$, so that a uniform prior in LISA coordinates recovers the exact uniform-in-SSB posterior. We adopt broad, uninformative uniform priors across all binary parameters (and on $\log_{10} S_a$, $\log_{10} S_I$ in 13D joint-PSD mode), summarized in Table~\ref{tab:stage4_config} of Appendix~\ref{app:training}. Sampling natively in the standard mass ratio $q = m_2/m_1$ rather than $m_1/m_2$ avoids the implicit $1/q^2$ prior bias toward unequal masses.

\topic{Bias-free seeding, eight-mode hops, and stopping criteria}
Because Stage~2 already conditioned on the same data stream, Stage-2 samples are never multiplied into the Stage-4 prior. Instead, they are used in two bias-free ways: (i) to find a local maximum-likelihood point and Fisher covariance ellipsoid for walker initialization ($65\%$ in the primary mode, $35\%$ spread across the other seven LISA-frame modes, and half of the tempered walkers drawn directly from Stage~2), and (ii) to fit an eight-component Gaussian mixture model (GMM) in $(\lambda_L, \sin\beta_L)$ used as an independence proposal with exact Metropolis--Hastings ratio $q(\mathbf{x}_{\mathrm{cur}})/q(\mathbf{x}_{\mathrm{prop}})$.

In the LISA frame, the $(\ell, m) = (2, 2)$ antenna response produces up to eight discrete sky modes generated by the dihedral group $(k, s) \in \{0, 1, 2, 3\} \times \{+1, -1\}$~\cite{Marsat2021}:
\begin{align}
  \lambda_L' &= (\lambda_L + k\pi/2) \bmod 2\pi, &
  \beta_L' &= s\beta_L, \nonumber \\
  \psi_L' &= (s\psi_L) \bmod \pi, &
  \cos\iota' &= s\cos\iota, \nonumber \\
  \phi_0' &= (\phi_0 + k\pi/2) \bmod 2\pi,
  \label{eq:eight_modes}
\end{align}
at fixed $t_L$. Every non-identity element of Eq.~(\ref{eq:eight_modes}) is volume-preserving ($\ln|\det J| = 0$). Stage~4 performs parallel-tempered MCMC sampling with \eryn{}, using five reversible proposals, including sky-hopping moves between the eight degenerate LISA sky modes (Table~\ref{tab:stage4_config}). We monitor convergence on the cold chain ($T = 1$) using the integrated autocorrelation time and the Gelman--Rubin statistic. We also estimate the posterior probability of each sky mode and the $50\%$ and $90\%$ credible sky areas, $A_{50}$ and $A_{90}$ (Appendix~\ref{app:sky_and_hyp}). To measure the practical speedup of Stage-2 seeding fairly, we compare Stage-2-seeded Stage~4 against search-seeded Stage~4 initialized from the Stage-2 blind GPU search rather than an unrealistic unseeded draw from the full prior.

% ============================================================================
\section{Results and Validation}
\label{sec:results}
% ============================================================================

We validate each stage independently on separate synthetic test datasets before testing the complete four-stage pipeline on pre-merger LISA streams.

\subsection{Stage 1: Multi-band pre-merger detection}
\label{sec:res_stage1}

\begin{table*}[tbp]
\caption{Stage~1 detection performance on simulated LISA data. Panel~A reports average precision (AP); panels~B and~C report tile-level MBHB detections and UCB frequency errors $\delta f$.}
\label{tab:stage1_results}
\centering
\small
\setlength{\tabcolsep}{3pt}
\renewcommand{\arraystretch}{1.16}
\begin{tabular*}{\linewidth}{@{\extracolsep{\fill}}llccccc@{}}
\hline\hline
\multicolumn{7}{@{}l}{\textbf{A. Detection on individual tiles}
\quad Test set with $5\,560$ injected sources} \\[2pt]
\textbf{Dataset} & \textbf{Source class} & \textbf{Tiles}
& \textbf{Precision} & \textbf{Recall} & $\mathrm{AP}_{50}$
& $\mathrm{AP}_{50:95}$ \\
\hline
Validation & All classes & $1\,000$ & --- & --- & $0.840$ & --- \\
Test & All classes & $500$ & $0.870$ & $0.748$ & $0.839$ & $0.660$ \\
Test & UCB & $500$ & $0.976$ & $0.875$ & $0.936$ & --- \\
Test & MBHB & $500$ & $0.764$ & $0.621$ & $0.742$ & --- \\
\hline
\end{tabular*}\par
\vspace{6pt}
\begin{tabular*}{\linewidth}{@{\extracolsep{\fill}}lcccc@{}}
\multicolumn{5}{@{}l}{\textbf{B. Full-band search over one month}
\quad $0.1$--$4.0\,\mathrm{mHz}$, 74 tiles, confidence threshold $0.5$} \\[2pt]
& \multicolumn{2}{c}{\textbf{Case~2} ($\Mc=6.97\times10^{5}\,\Msun$)}
& \multicolumn{2}{c}{\textbf{Case~1} ($\Mc=3.90\times10^{6}\,\Msun$)} \\
\cline{2-3}\cline{4-5}
\textbf{Time to merger} & \textbf{SNR} & \textbf{MBHB tiles}
& \textbf{SNR} & \textbf{Signal band} (mHz) \\
\hline
$24\,\mathrm{h}$ & $59$ & $4$ & $3.2$ & $0.09$--$0.15$ \\
$6\,\mathrm{h}$  & $133$ & $4$ & --- & --- \\
$1\,\mathrm{h}$  & $317$ & $4$ & $26$ & $0.23$--$0.44$ \\
\multicolumn{5}{@{}l}{\textit{Case~2 foreground}\quad
30 UCBs plus confusion noise,\quad $21/21$ UCBs recovered at $\rho\geq10$,\quad 0 false positives.} \\
\hline
\end{tabular*}\par
\vspace{6pt}
\begin{tabular*}{\linewidth}{@{\extracolsep{\fill}}lccccccc@{}}
\multicolumn{8}{@{}l}{\textbf{C. Sensitivity to the whitening PSD}
\quad $S_0=S_n+S_c$,\quad $f_0=2\,\mathrm{mHz}$} \\[2pt]
& \multicolumn{4}{c}{\textbf{UCB-only scan}}
& \multicolumn{3}{c}{\textbf{Case~2 at $1\,\mathrm{h}$ before merger}} \\
\cline{2-5}\cline{6-8}
\noalign{\vskip 3pt}
\textbf{Whitening PSD}
& \shortstack{UCBs\\recovered}
& \shortstack{Spurious\\detections}
& \shortstack{$\max|\delta f|$\\($\mu\mathrm{Hz}$)}
& \shortstack{False MBHB\\alerts}
& \shortstack{UCB\\detections}
& \shortstack{MBHB\\tiles}
& \shortstack{Median MBHB\\confidence} \\
\hline
$S_0$                          & $25/25$ & $0$ & $0.52$ & $0$ & $24$ & $4$ & $0.75$ \\
$0.7S_0$ or $1.3S_0$           & $25/25$ & $0$ & $0.52$ & $0$ & $24$ & $4$ & $0.75$ \\
$(f/f_0)^{\pm0.5} S_0$          & $25/25$ & $0$ & $0.52$ & $0$ & $24$ & $4$ & $0.75$ \\
$S_n$ only                    & $25/25$ & $1$ & --- & --- & $24$ & $4$ & $0.75$ \\
\multicolumn{8}{@{}l}{\textit{UCB-only scan}\quad
$0.5$--$6.0\,\mathrm{mHz}$,\quad 105 tiles,\quad 25 UCBs with $\rho\in[11.6,61.4]$ plus confusion noise.} \\
\hline\hline
\end{tabular*}\par
\end{table*}

\begin{figure*}[tbp]
\centering
\includegraphics[width=0.88\textwidth]{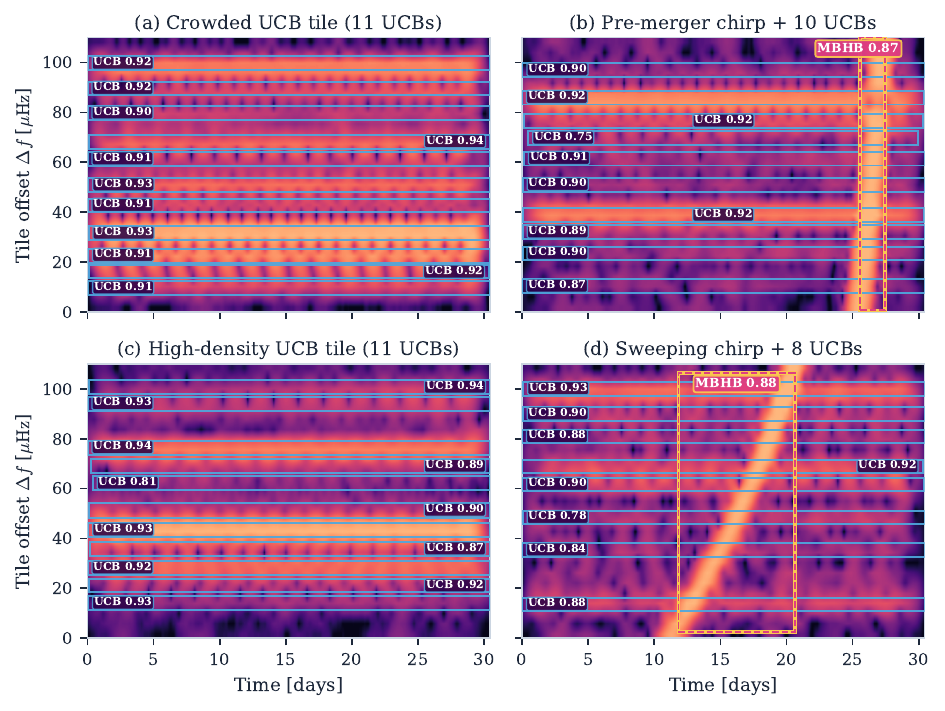}
\caption{Example \textsc{YOLO26n} detections on test tiles ($110\,\mu\mathrm{Hz} \times 30.4\,\mathrm{d}$). Panels (a, c) show UCB tracks (blue boxes); panels (b, d) show rising MBHB chirps (gold/pink) crossing bright UCBs.}
\label{fig:stage1_examples}
\end{figure*}

Mean average precision at a fixed overlap threshold was nearly identical on the validation and independent test sets (Table~\ref{tab:stage1_results}, panel~A). Even in crowded tiles, \textsc{YOLO26n} detected UCBs more reliably than pre-merger MBHBs. Missed UCBs tended to lie near the SNR threshold or close to a brighter source. Faint inspirals were particularly difficult to identify when only a short segment of the chirp crossed a tile. Figure~\ref{fig:stage1_examples} illustrates both source classes. Training and validation curves appear in Fig.~\ref{fig:stage1_train} of Appendix~\ref{app:training}.

The \emph{Sangria}-like Case~2 inspiral spanned multiple tiles and triggered an alert at every epoch tested, starting a day before merger (Table~\ref{tab:stage1_results}, panel~B). The detector also recovered all UCBs above the SNR threshold without false positives. The more massive Case~1 binary had a lower SNR at both epochs common to the two cases. A day before merger, its signal lay partly below the search band.

To assess detection before the global fit converges, we varied the PSD used for whitening (Table~\ref{tab:stage1_results}, panel~C). Neither rescaling nor tilting the PSD affected UCB recovery in the UCB-only scan. Omitting Galactic confusion from the PSD introduced a single spurious detection. In Case~2, the UCB count, the number of tiles with an MBHB detection, and the median MBHB confidence remained unchanged across all PSD choices.

\subsection{Stage 2: Blind pre-merger calibration, foreground robustness, and countdown}
\label{sec:res_stage2}

\begin{figure*}[tbp]
\centering
\includegraphics[width=0.96\textwidth]{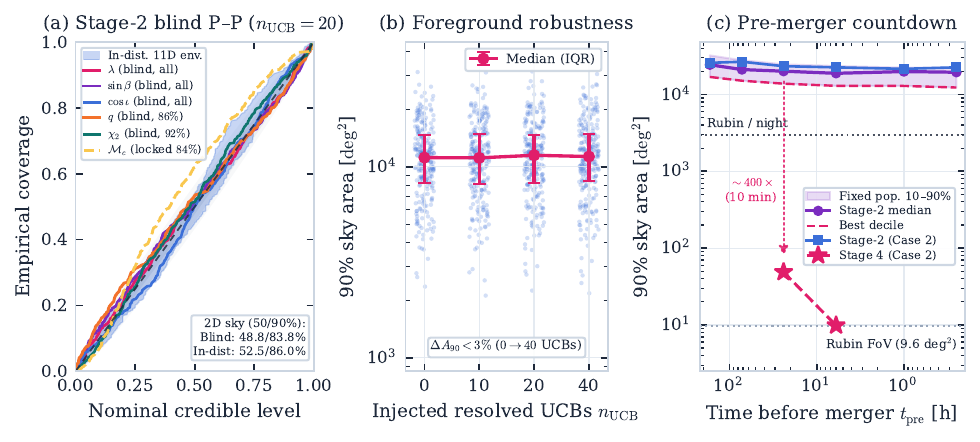}
\caption{Stage~2 calibration and pre-merger sky localization. (a)~Blind P--P coverage across 500 tests with 20~UCBs, including $\Mc$ within $4\%$ search error (gold) and the in-distribution 11D recalibrated envelope (blue band). (b)~Median and interquartile range of $A_{90}$ versus injected UCB count. (c)~Pre-merger $A_{90}$ evolution for 39 binaries and Case~2, with Stage~4 refinements (stars).}
\label{fig:stage2}
\end{figure*}

Phase~3 fine-tuning improved posterior coverage most for the mass ratio and effective spin (Table~\ref{tab:stage2_cal}). The blind GPU search of Sec.~\ref{sec:stage2} typically recovered the chirp mass and merger time accurately but often left $q$ poorly constrained. With the narrow reference distribution used in Phase~2, \textsc{FlowHet} tended to reproduce errors in the search estimate of $q$. Broadening this distribution and introducing ridge compensation substantially reduced the mass-ratio rank bias.

The largest remaining coverage deficits were in merger time and chirp mass. For weak signals, the search sometimes selected a secondary peak in chirp mass, placing the truth outside the finite-sample flow support. Applying five-fold out-of-sample marginal recalibration [Eq.~(\ref{eq:recal})] directly to the blind Phase~3 posteriors restores nominal $90\%$ coverage and zero rank bias across ten of the twelve parameters---including $q$ and $\chi_{\mathrm{eff}}$---while raising $\tpre$ coverage and exposing the remaining blind-search support ceiling in $\Mc$ (Table~\ref{tab:stage2_cal}). Merger-time coverage improved further when we restricted the analysis to events with accurate chirp-mass estimates. The calibration curves and full diagnostics appear in Fig.~\ref{fig:stage2}(a) and Appendix~\ref{app:heterodyne}.

\begin{table}[tbp]
\caption{Coverage of nominal $90\%$ credible regions across 500 blind tests with 20~UCBs (central 1D intervals, HPD sky regions), before and after five-fold out-of-sample Eq.~(\ref{eq:recal}) recalibration.}
\label{tab:stage2_cal}
\centering
\small
\setlength{\tabcolsep}{2.2pt}
\renewcommand{\arraystretch}{1.18}
\begin{tabular*}{\linewidth}{@{\extracolsep{\fill}}lrrrr@{}}
\hline\hline
\textbf{Quantity} & \textbf{Ph.~2} & \textbf{Ph.~3} & \textbf{$\Delta$} & \textbf{Recal.} \\
 & (\%) & (\%) & (pp) & (\%) \\
\hline
Mass ratio, $q$                       & $9.6$  & $86.2$ & $+76.6$ & $90.4$ \\
Effective spin, $\chi_{\mathrm{eff}}$ & $45.8$ & $88.0$ & $+42.2$ & $90.2$ \\
Time to merger, $\tpre$               & $50.2$ & $72.8$ & $+22.6$ & $81.6$ \\
Chirp mass, $\Mc$                     & $58.4$ & $79.0$ & $+20.6$ & $79.2$ \\
Joint sky position                    & $84.8$ & $83.8$ & $-1.0$  & ---    \\
\hline\hline
\end{tabular*}
\end{table}

The two flows yielded nearly identical median sky areas, and joint sky coverage fell below the nominal $90\%$ level in both phases. In a separate test, the median sky area remained nearly constant as we increased the number of unsubtracted UCBs [Fig.~\ref{fig:stage2}(b)].

As merger approached, the median signal-to-noise ratio rose sharply, but the median Stage~2 sky area shrank only modestly. For \emph{Sangria} Case~2, Stage~4 used the alert posterior as its starting point and substantially narrowed the sky region at both epochs in about ten minutes per run on a single GPU [Fig.~\ref{fig:stage2}(c) and Sec.~\ref{sec:res_stage4}].

\subsection{Stage 3: Galactic binary calibration and subtraction}
\label{sec:res_stage3}

\begin{figure*}[tbp]
\centering
\includegraphics[width=0.96\textwidth]{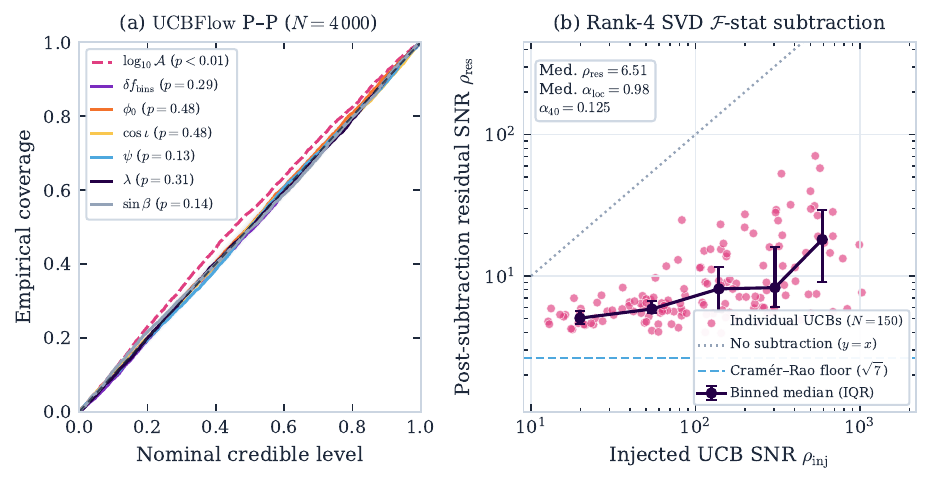}
\caption{Stage~3 Galactic binary calibration and subtraction. (a)~P--P curves for \textsc{UCBFlow} across $4\,000$ test binaries ($\rho > 8$) with $1\sigma\text{--}3\sigma$ binomial bands; $\log_{10}\mathcal{A}$ (dashed) is unused by linear subtraction. (b)~Post-subtraction residual SNR versus injected SNR across $150$ binaries, compared with unsubtracted signals and the $\sqrt{7}$ Cram\'er--Rao floor.}
\label{fig:stage3}
\end{figure*}

\begin{table}[tbp]
\caption{Stage~3 performance on test UCBs and the \emph{Sangria} Case~2 stream (30~UCBs plus confusion noise), where $\alpha$ is the whitened residual-to-noise amplitude ratio ($\alpha_{\mathrm{loc}}$ in UCB core bins, $\alpha_{40}$ full-band for 40 sources); full-band residuals exclude the MBHB signal.}
\label{tab:stage3_results}
\centering
\small
\setlength{\tabcolsep}{2.5pt}
\renewcommand{\arraystretch}{1.17}
\begin{tabular*}{\linewidth}{@{\extracolsep{\fill}}lr@{}}
\hline\hline
\noalign{\vskip 2pt}
\textbf{A. Posterior calibration} & $4\,000$ UCBs, $\rho>8$ \\[1pt]
Neighbor-overlap mixing & $50\%$ \\
Marginals with $p_{\mathrm{KS}}>0.05$ & 6 of 7 \\
$p$-value range for these marginals & $0.13$--$0.48$ \\
Marginal with $p_{\mathrm{KS}}\leq0.05$ & $\log_{10}\mathcal{A}$ \\
\noalign{\vskip 2pt}
\hline
\noalign{\vskip 3pt}
\textbf{B. Frequency estimation} & $1\,000$ UCBs, $\rho>50$ \\[1pt]
Median absolute error & $81.3\,\mathrm{nHz}$ ($0.214$ bins) \\
Inference time per source & $15.9\,\mathrm{ms}$ \\
\noalign{\vskip 2pt}
\hline
\noalign{\vskip 3pt}
\textbf{C. Rank-4 SVD subtraction} & \\
Local residual, $\alpha_{\mathrm{loc}}$ & $0.98$ \\
40-source residual, $\alpha_{40}$ & $0.125$ \\
Detected UCBs subtracted in Case~2 & 21 \\
Case~2 subtraction time & $9.8\,\mathrm{s}$ \\
\noalign{\vskip 2pt}
\hline
\end{tabular*}\par
\vspace{3pt}
\begin{tabular*}{\linewidth}{@{\extracolsep{\fill}}lrrr@{}}
\textbf{Metric} & \textbf{Before} & \textbf{After} & \textbf{Reduction} \\
\hline
Median SNR (150 UCBs) & $121$ & $6.51$ & $18.6\times$ \\
Full-band residual (Case~2) & $4.77$ & $0.26$ & $18.3\times$ \\
\hline\hline
\end{tabular*}
\end{table}

On the independent UCB test set with instrumental noise, confusion noise, and neighbor-overlap mixing, six of the seven marginal posteriors of \textsc{UCBFlow} pass the Kolmogorov--Smirnov uniformity test [Fig.~\ref{fig:stage3}(a) and Table~\ref{tab:stage3_results}]. Only $\log_{10}\mathcal{A}$ departs from uniformity, reflecting the interaction of sky and inclination degeneracies with prior boundaries over a one-month observation. Because Eq.~(\ref{eq:svd_proj}) solves all four linear amplitude combinations analytically without using $\log_{10}\mathcal{A}$, this departure does not affect foreground cleaning.

For bright binaries, the posterior median locates the signal frequency well inside the capture range of the two-stage linear grid search, running at millisecond throughput per source (Table~\ref{tab:stage3_results}). Closed-form rank-4 projection removes the bulk of each Galactic line across unseen test sources, reducing the core-bin residual near the stationary noise floor [Fig.~\ref{fig:stage3}(b)]. On the live Case~2 stream, subtracting all Stage~1 detections completes in under ten seconds and lowers the full-band non-MBHB residual to the confusion-noise baseline (Table~\ref{tab:stage3_results}).

\subsection{Stage 4: End-to-end Bayesian convergence and sky modes}
\label{sec:res_stage4}

\begin{table*}[tbp]
  \caption{Stage~4 parallel-tempered MCMC (\eryn{}, native $q = m_2/m_1$ prior) benchmarks on pre-merger \emph{Sangria} Case~2 ($\Mc = 6.967 \times 10^{5}\,\Msun$, $q = 0.766$, $\chi_{1,2} = -0.450, +0.397$, $D_L = 7.71\,\mathrm{Gpc}$, $\beta_L = -1.6^\circ$) on one RTX~2080~Ti GPU.}
  \label{tab:stage4_pe}
  \begin{ruledtabular}
  \begin{tabular}{llcccccc}
    Epoch ($\rho$) & Dataset / Likelihood & Seed & Wall [min] & $A_{90}$ [$\mathrm{deg}^2$] & $A_{50}$ [$\mathrm{deg}^2$] & $\max\hat{R}$ / $N/\tau$ & ESS \\
    \hline
    $24\ \mathrm{h}$ ($58.8$) & Subtracted / Gaussian & Alert & $10.51$ & $48.86$ & $10.35$ & $1.010$ / $88.9$ & $3\,911$ \\
    $24\ \mathrm{h}$ ($58.8$) & Subtracted / Joint PSD (13D)$^{\mathrm{a}}$ & Alert & $18.29$ & $24.35$ & $6.68$ & $1.021$ / $56.4$ & $2\,480$ \\
    $24\ \mathrm{h}$ ($58.8$) & Subtracted / Gaussian & Search & $9.93$ & $42.34$ & $10.82$ & $1.010$ / $129.8$ & $5\,711$ \\
    $24\ \mathrm{h}$ ($58.8$) & Clean / Gaussian & Search & $6.80$ & $44.40$ & $8.44$ & $1.012$ / $118.3$ & $5\,206$ \\
    $24\ \mathrm{h}$ ($58.8$) & Foreground / Gaussian & Search & $6.46$ & $48.22$ & $13.69$ & $1.008$ / $133.1$ & $5\,858$ \\
    $24\ \mathrm{h}$ ($58.8$) & Foreground / \textsc{HyperWave} (27D) & Search & $10.53$ & $31.83$ & $7.64$ & $1.017$ / $88.9$ & $4\,980$ \\
    $6\ \mathrm{h}$ ($133.2$) & Subtracted / Gaussian & Alert & $9.48$ & $9.87$ & $1.75$ & $1.017$ / $108.2$ & $4\,759$ \\
    $1\ \mathrm{h}$ ($316.7$) & Subtracted / Gaussian & Alert & $23.45$ & $13.05$ & $2.23$ & $1.048$ / $50.0$ & $2\,200$ \\
  \end{tabular}
  \end{ruledtabular}
  \begin{flushleft}
  \footnotesize $^{\mathrm{a}}$Recovers $\log_{10}(S_a / \mathrm{m^2\,s^{-4}\,Hz^{-1}}) = -29.060^{+0.007}_{-0.008}$ (truth $-29.046$) and $\log_{10}(S_I / \mathrm{m^2\,Hz^{-1}}) = -21.453 \pm 0.011$ (truth $-21.648$, absorbing excess variance from nine unsubtracted $\rho < 10$ UCBs).
  \end{flushleft}
\end{table*}

We validate the complete four-stage hand-off on the pre-merger \emph{Sangria} Case~2 binary embedded in one month of instrumental noise, Galactic confusion, and $30$ injected UCBs (parameters in Table~\ref{tab:stage4_pe}). Across all tested configurations and countdown epochs, the GPU Stage-4 \bbhx{} likelihood matches the noiseless injected waveform to machine precision, eliminating frame-convention mismatches across stages.

\begin{figure*}[tbp]
\centering
\includegraphics[width=0.90\textwidth]{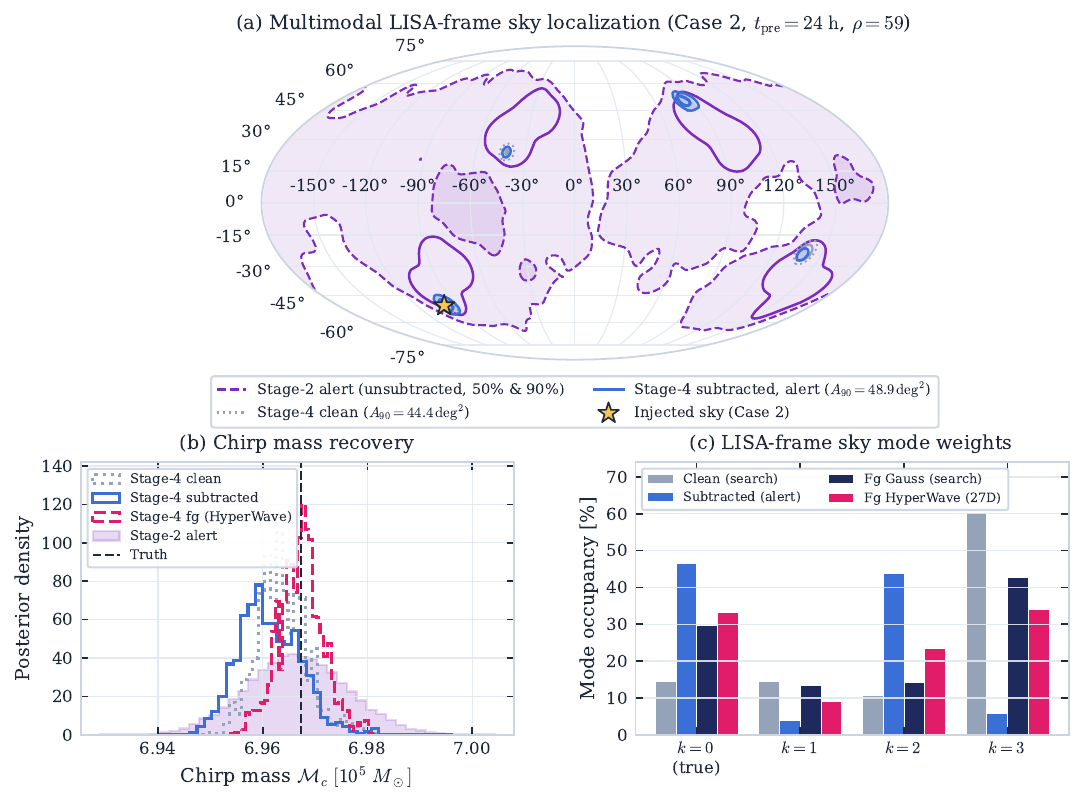}
\caption{Stage~4 multimodal localization and parameter recovery on Case~2 ($\tpre = 24\,\mathrm{h}$, $\rho = 58.8$). (a)~LISA-frame sky posteriors from Stage~2 (violet) and Stage~4 on clean (grey) and subtracted (blue) data, with truth (gold star). (b)~Marginal $\Mc$ posteriors across stages compared with truth. (c)~Occupancy across the four azimuthal modes $k \in \{0,\ldots,3\}$ for clean, subtracted, and unsubtracted Gaussian and 27D \textsc{HyperWave} runs.}
\label{fig:stage4}
\end{figure*}

\begin{figure*}[tbp]
\centering
\includegraphics[width=0.72\textwidth]{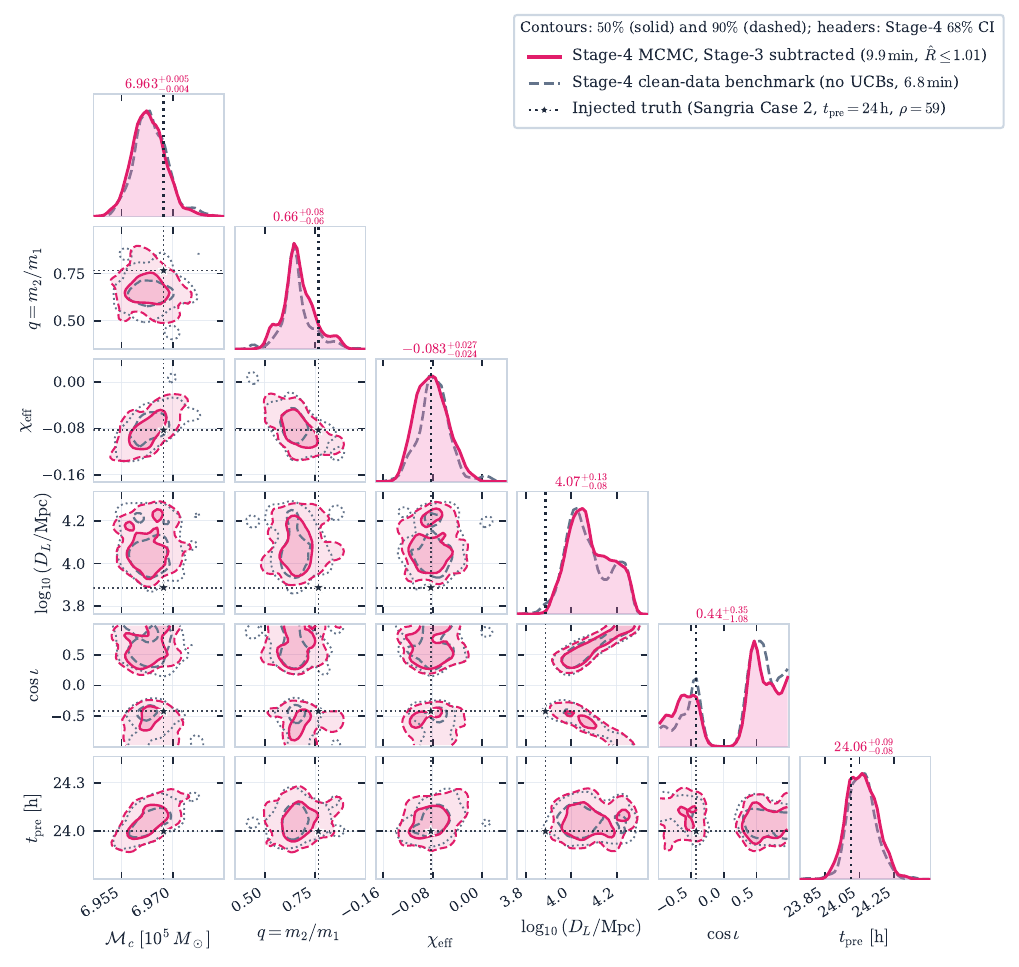}
\caption{Six-dimensional Stage~4 posterior on Case~2 ($\tpre = 24\,\mathrm{h}$, $\rho = 58.8$) showing $50\%$ (solid) and $90\%$ (dashed) contours for the Stage-3-subtracted stream (pink, search-seeded, Table~\ref{tab:stage4_pe}), the UCB-free clean benchmark (grey), and injected truth (black dotted lines and stars). Stage~3 subtraction recovers the clean posterior without bias.}
\label{fig:corner_case2}
\end{figure*}

Table~\ref{tab:stage4_pe}, Fig.~\ref{fig:stage4}, and Fig.~\ref{fig:corner_case2} summarize the Case~2 benchmarks. A day before merger, Stage~4 converges within roughly ten minutes across all clean, unsubtracted, and subtracted configurations, returning consistent sky areas and high effective sample sizes. Because Case~2 lies close to the LISA constellation plane, the reflected pairs $s = \pm 1$ of Eq.~(\ref{eq:eight_modes}) nearly coincide and the eight-mode degeneracy manifests as four azimuthal islands separated by $\Delta\lambda_L = \pi/2$ [Fig.~\ref{fig:stage4}(a)]. Even without foreground subtraction, the Stage~2 alert places its $50\%$ islands directly over all four LISA-frame modes, while alert-seeded Stage~4 populates and mixes across all four azimuthal islands, placing the dominant posterior weight in the true and antipodal modes [Fig.~\ref{fig:stage4}(c)]. On the unsubtracted foreground stream, switching to the 27-dimensional joint \textsc{HyperWave} likelihood [Eq.~(\ref{eq:hyperbolic})] isolates heavy tails strictly to the high-frequency UCB bands, keeping the low-frequency chirp bands Gaussian and recovering the true chirp mass and mass ratio without bias while boosting weight in the true sky mode (Table~\ref{tab:stage4_pe} and Appendix~\ref{app:sky_and_hyp}). Likewise, in Fig.~\ref{fig:stage4}(b), the slight offset between the Gaussian-likelihood Stage-4 posterior on the subtracted stream and the clean benchmark reflects residual variance from imperfect subtraction and faint unsubtracted UCBs, whereas joint \textsc{HyperWave} tracks the true chirp mass closely even without foreground subtraction.

As coalescence approaches, the pre-merger localization tightens sharply (Table~\ref{tab:stage4_pe}). With the global sky and inclination check during initialization preventing local edge-on traps, alert-seeded Stage~4 reaches a single Vera~C.~Rubin Observatory field of view ($9.6\,\mathrm{deg}^2$) six hours before merger in under ten minutes, and then plateaus through the final hour as LISA moves negligibly along its orbit for this near-plane source. Enabling joint 13-dimensional inference over the binary and unknown instrumental noise amplitudes converges smoothly on the same subtracted stream (Table~\ref{tab:stage4_pe}): the low-frequency acceleration noise matches truth accurately, while the high-frequency optical-metrology amplitude absorbs the excess variance of the faint unsubtracted UCBs left below threshold without biasing the binary parameters.

To test generality beyond a single near-plane source and a single Galactic realization, we ran the full four-stage pipeline end-to-end across five diverse pre-merger binaries embedded in independent foreground draws (Table~\ref{tab:multievent}). On all four binaries below $\Mc = 10^{6}\,\Msun$, Stage~1 recovers virtually all resolvable UCBs without false positives and triggers the multi-tile MBHB alert, Stage~2 locks blindly onto chirp mass and merger time, and Stage~3 cleans the Galactic foreground cleanly. In particular, the two off-plane binaries (Cases~4 and~6) directly demonstrate reversible recovery of the reflected $s = -1$ LISA hemisphere via Eq.~(\ref{eq:eight_modes}), cleanly splitting posterior probability across both hemispheres (Table~\ref{tab:multievent}). The light, high-SNR Case~5 binary concentrates into a single sharp sky island, whereas the heavy, distant \emph{Sangria} Case~3 binary illustrates the physical high-mass pre-merger ceiling of tiled spectrogram detection: even an hour before merger its chirp crosses only one frequency tile (below our two-tile coincidence gate), while Stages~1 and~3 still recover and subtract all resolvable UCBs in the stream (Table~\ref{tab:multievent}).

\begin{table*}[tbp]
  \caption{End-to-end four-stage validation across five pre-merger MBHBs and five independent $30$-UCB foreground realizations (seeds~0, 22, 33, 44, 11) with alert-seeded \eryn{} MCMC; $\alpha$ is the full-band whitened non-MBHB residual-to-noise amplitude ratio.}
  \label{tab:multievent}
  \begin{ruledtabular}
  \begin{tabular}{lccccccc}
    Event & $\Mc\,[10^{5}\Msun]$ / & $\tpre$ & Stage~1 & Blind search & Stage~3 & Stage~4 & Sky modes \\
    (seed) & $q$ / $\beta_L$ & ($\rho$) & UCB; tiles & $|\Delta\Mc|$; $|\Delta t|$ & $\alpha$ & $A_{90}$ [$\mathrm{deg}^2$]; $\hat{R}$ (wall) & ($s=+1/-1$) \\
    \hline
    Case~2 (0) & $6.97 / 0.77 / -1.6^\circ$ & $24\ \mathrm{h}$ ($59$) & $21/21$ ($0$ FP); $4$ & $0.009\%$; $3.2\ \mathrm{m}$ & $0.303$ & $48.9$; $1.010$ ($10.5\ \mathrm{m}$) & $4/8$ ($50/50\%$) \\
    Case~4 (22) & $4.50 / 0.65 / +32.0^\circ$ & $24\ \mathrm{h}$ ($130$) & $20/21$ ($0$ FP); $4$ & $0.036\%$; $9.1\ \mathrm{m}$ & $0.188$ & $2032$; $1.035$ ($20.0\ \mathrm{m}$) & $6/8$ ($53/47\%$) \\
    Case~5 (33) & $2.50 / 0.80 / -26.0^\circ$ & $24\ \mathrm{h}$ ($216$) & $25/25$ ($0$ FP); $8$ & $0.020\%$; $1.1\ \mathrm{m}$ & $0.547$ & $91.0$; $1.107^{\mathrm{a}}$ ($21.8\ \mathrm{m}$) & $1/8$ ($0/100\%$) \\
    Case~6 (44) & $7.50 / 0.35 / +24.0^\circ$ & $12\ \mathrm{h}$ ($213$) & $25/25$ ($0$ FP); $3$ & $0.086\%$; $1.6\ \mathrm{m}$ & $0.161$ & $247.5$; $1.015$ ($11.9\ \mathrm{m}$) & $4/8$ ($39/61\%$) \\
    Case~3 (11)$^{\mathrm{b}}$ & $12.0 / 0.62 / -12.6^\circ$ & $1\ \mathrm{h}$ ($56$) & $20/20$ ($1$ FP); $1$ & --- & $1.185$ & --- & --- \\
  \end{tabular}
  \end{ruledtabular}
  \begin{flushleft}
  \footnotesize $^{\mathrm{a}}$Intrinsic parameters converge tightly ($\hat{R} \le 1.016$); sky longitude reaches $\hat{R} = 1.107$ at the $2\,500$-step cap inside the reflected antipodal island ($s = -1, k = 2$).
  $^{\mathrm{b}}$Heavy, distant binary ($D_L = 41.2\ \mathrm{Gpc}$) whose pre-merger track terminates at $0.65\ \mathrm{mHz}$, crossing only one tile (below the two-tile MBHB coincidence gate).
  \end{flushleft}
\end{table*}

While Stage~2 supplies rapid sky localization and early-warning parameter envelopes directly on unsubtracted data [Figs.~\ref{fig:stage2} and~\ref{fig:stage4}(a)], Stage~4 delivers the final science-grade parameter posteriors. Figure~\ref{fig:corner_case2} compares the converged six-dimensional Stage-4 posteriors on the Stage-3-subtracted foreground stream against the UCB-free clean-data benchmark for pre-merger \emph{Sangria} Case~2. Across all six physical parameters---chirp mass, mass ratio, effective spin, luminosity distance, inclination, and time to merger---the foreground-subtracted posterior reproduces the clean-data benchmark without bias and encloses the injected binary.

\FloatBarrier
% ============================================================================
\section{Science with advance warning and the mass--brightness trade-off}
\label{sec:advance_warning}
% ============================================================================

Receiving advance warning before coalescence enables targeted searches for electromagnetic (EM) counterparts that evolve before, during, and after merger when an MBHB merges inside an active galactic nucleus (AGN) disk~\cite{Bogdanovic2022,Casey-Clyde22}. Confidently establishing an EM counterpart yields an independent host-galaxy redshift, allowing standard-siren constraints on $\Lambda$CDM cosmology and on MBHB growth alongside galaxy evolution. The earlier a merging binary is localized, the longer the baseline available to integrate predicted pre-merger oscillatory signatures, and the higher the confidence of EM--GW association within a large three-dimensional search volume. Key predicted pre-merger signatures include gas sloshing between minidisks in eccentric disk cavities~\cite{Bowen17,Avara24,Tiwari25}, relativistic Doppler boosting of optical and X-ray emission~\cite{McK13,McK15}, disk-induced binary precession, and tidal lumps interacting with minidisks~\cite{Duffell20,Tiede22,Tiede24}. Extended advance warning also establishes the pre-merger continuum baseline needed to identify the prompt post-merger dimming expected as the surrounding accretion disk relaxes following gravitational-wave mass loss~\cite{ONeill09,Bogdanovic2022}.

Because many active galaxies can occupy a pre-merger error volume, ruling out unrelated AGN variability is essential~\cite{Graham17}. Short-timescale fluctuations---including quasi-periodic variability from disk hotspots or localized thermal heating and cooling---can mimic pre-merger signatures. The relevant gas timescales scale directly with total binary mass $M_{\mathrm{MBHB}}$, orbital separation $a_{100} = a / (100\,r_g)$ (with $r_g = G M_{\mathrm{MBHB}}/c^2$), viscosity parameter $\alpha_{0.1} = \alpha / 0.1$, and disk aspect ratio $h_{0.1} = (H/a)/0.1$:
\begin{align}
  T_{\mathrm{orb}} &\sim 300\ \mathrm{ks}\,M_7\,a_{100}^{3/2}
                    \approx 3.5\ \mathrm{d}\,M_7\,a_{100}^{3/2}, \nonumber \\
  T_{\mathrm{th}}  &\sim T_{\mathrm{orb}}\,\alpha^{-1}
                    \approx 5\ \mathrm{weeks}\,M_7\,a_{100}^{3/2}\,\alpha_{0.1}^{-1}, \nonumber \\
  T_{\mathrm{visc}} &\sim T_{\mathrm{orb}}\,\alpha^{-1}(H/a)^{-2}
                    \approx 10\ \mathrm{yr}\,M_7\,a_{100}^{3/2}\,\alpha_{0.1}^{-1}\,h_{0.1}^{-2},
  \label{eq:disk_timescales}
\end{align}
where $M_7 = M_{\mathrm{MBHB}} / (10^7\ \Msun)$. Across the LISA band, pre-merger gravitational localization and electromagnetic brightness pull in opposite mass directions. Lighter binaries ($M \sim 10^{5}\text{--}10^{6}\ \Msun$, such as our Case-2 benchmark, where $T_{\mathrm{orb}} \sim 8\ \mathrm{h}$ at $a_{100} = 1$) enter LISA's most sensitive band earlier and accumulate high pre-merger SNR hours to days before merger, yielding compact sky regions, whereas heavier binaries ($M \sim 10^{7}\ \Msun$) remain at lower gravitational-wave frequency until shortly before coalescence even though their higher Eddington luminosities power brighter circumbinary-disk and jet counterparts~\cite{Mangiagli2022}. In both mass regimes, false positives can be rejected by searching for an evolving periodic signal that ceases at coalescence followed by an abrupt drop in continuum emission; absence of this post-merger drop eliminates most unrelated variable AGN. Early-time observations also constrain disk parameters ($\alpha$, $H/a$) in the true host, and because circumbinary light curves depend sensitively on binary eccentricity $e$ and mass ratio $q$~\cite{Siwek2026}, advance warning enables direct cross-talk between GW and EM parameter constraints. Quantifying the net multimessenger discovery yield across this mass--brightness trade-off for wide-field optical and X-ray observatories requires a dedicated population study beyond a single benchmark source.

% ============================================================================
\section{Discussion and Conclusions}
\label{sec:discussion}
% ============================================================================

The ability of LISA to observe MBHBs before coalescence offers a unique opportunity to study the final stages of binary evolution through coordinated gravitational-wave and electromagnetic observations. Realizing this potential requires rapid identification of inspiraling binaries and increasingly precise sky localizations as the merger approaches.

In this work, we introduced \heron{}, a hybrid framework that combines machine learning with Bayesian inference for low-latency analysis of LISA observations. Using one-month simulated data streams, we demonstrated that initial posterior estimates can be obtained within seconds in the presence of an unsubtracted Galactic foreground. We further showed that accounting for uncertainties in the initial search during training substantially improves the recovery of intrinsic binary parameters, particularly the mass ratio and effective spin.

Sky localization remains challenging even as the signal strength increases, owing to the multimodal structure of the pre-merger posterior. The rapid estimates provided by \textsc{FlowHet} nevertheless offer an effective starting point for subsequent Bayesian refinement. On the \emph{Sangria} Case~2 benchmark, posterior refinement converges in approximately ten minutes on a single GPU. The $90\%$ credible sky area decreases by a factor of five between 24 and 6 hours before merger, reaching a size comparable to the field of view of the Vera~C.~Rubin Observatory.

Several extensions will be necessary to apply \heron{} to flight data. Our baseline analysis assumes equal arm lengths, a known instrumental noise spectrum, and an analytic Galactic confusion background. Extending the framework to realistic LISA observations will require second-generation TDI and a treatment of potential noise correlations between channels. Our results provide a first step in this direction through the robustness of source detection to the tested noise perturbations and the joint inference of binary and noise parameters.

As the mission progresses, \heron{} could operate alongside a running LISA global fit~\cite{Littenberg2023glass,Katz2024,Strub2024,Deng2025}, incorporating updated noise estimates and Galactic binary catalogs. This would allow the pipeline to focus on newly resolved sources and residual foreground contamination. Further improvements could be achieved through noise-conditioned training~\cite{Dax2021} and learned sampling proposals trained at equilibrium for heavily blended sources or extended higher-dimensional runs~\cite{Sasli2026RJMCMC} (Appendix~\ref{app:sky_and_hyp}).

An important direction for future work is the inclusion of higher waveform harmonics, spin precession, and orbital eccentricity. Higher harmonics are particularly promising for early-warning applications because they can break several of the degeneracies that limit pre-merger sky localization~\cite{Marsat2021}. Mode-by-mode heterodyning provides a natural extension of the current framework~\cite{Leslie2021}. Longer observations and simultaneously overlapping MBHB signals will also require further investigation, including the development of joint multi-source inference strategies.

Ultimately, the scientific value of advance warning lies in the opportunity to observe these systems as they evolve towards coalescence. Rapid alerts could allow electromagnetic observatories to establish a pre-merger baseline, while progressively refined sky maps could guide subsequent observations. Together, these capabilities could enable coordinated searches for electromagnetic counterparts and provide new insights into the astrophysical environments of merging massive black holes.

% ============================================================================
\section*{Code Availability}
% ============================================================================

The full \heron{} codebase, configuration files, and trained weights are publicly available at
\url{https://github.com/asasli/HERON}.

% ============================================================================
\begin{acknowledgments}
A.S.\ and M.W.C.\ acknowledge support from the National Science Foundation under grant numbers PHY-2308862 and PHY-2117997. A.S., M.W.C., and V.M.\ acknowledge support from the Norwegian Centennial Chair Program (NOCC) through a transatlantic mini-grant award. A.S., M.W.C., and M.L.K.\ acknowledge support from NASA under grant number 24-LPS24-0009. N.K.\ was supported by the Hellenic Foundation for Research and Innovation (H.F.R.I.) under the 4th Call for HFRI Research Projects to support Post-doctoral Researchers (Project No.~28418). N.S.\ and N.K.\ acknowledge support from the Gr-PRODEX 2019 funding program (PEA 4000132310). N.S.\ acknowledges funding from H.F.R.I.\ Project No.~26254. B.M.\ and K.E.S.F.\ are supported by NSF AST-2206096, AST-1831415, and Simons Foundation Grant 533845. This publication is part of a project that has received funding from the European Union's Horizon Europe Research and Innovation Programme under Grant Agreement No.~101131928. We acknowledge the computational resources provided by the Minnesota Supercomputing Institute (MSI) at the University of Minnesota.
\end{acknowledgments}

% ============================================================================
\appendix
\section{Network architectures, priors, and inference settings}
\label{app:training}
% ============================================================================

\begin{figure}[tbp]
\centering
\includegraphics[width=\columnwidth]{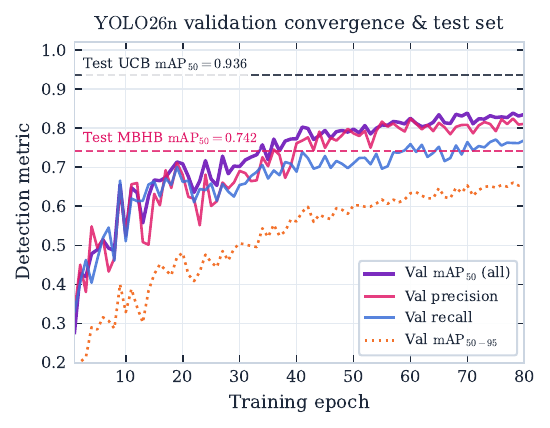}
\caption{Stage~1 \textsc{YOLO26n} validation metrics across $80$ training epochs compared with independent test-set $\mathrm{mAP}_{50}$ benchmarks on $500$ crowded tiles.}
\label{fig:stage1_train}
\end{figure}

To keep the main text focused on the physical and statistical structure of \heron{}, this appendix collects the complete simulation priors, dataset splits, network architectures, training hyperparameters, and Bayesian sampler configurations for Stages~1--4 in Tables~\ref{tab:stage1_data}--\ref{tab:stage4_config}, while Fig.~\ref{fig:stage1_train} documents the Stage-1 \textsc{YOLO26n} validation convergence across training epochs.

\begin{table*}[tbp]
\caption{Simulation priors and training settings for Stage~1 ($\mathrm{SNR}_{\mathrm{tile}} \geq 10$, $t_c > \Tobs$). $\mathcal{U}$ and $\log\mathcal{U}$ denote uniform and log-uniform distributions.}
\label{tab:stage1_data}
\renewcommand{\arraystretch}{1.02}
\begin{ruledtabular}
\begin{tabular}{lll}
\textbf{Component} & \textbf{Parameter} & \textbf{Value or distribution} \\
\hline
\noalign{\vskip 4pt}
\textbf{Spectrograms}
    & Image dimensions
    & $640 \times 640$ pixels \\
    & Tile bandwidth
    & $110\,\mu\mathrm{Hz}$ (27 STFT bins) \\
    & Lower frequency edge, $f_{\mathrm{lo}}$
    & $\log\mathcal{U}[0.40,\,3.50]\,\mathrm{mHz}$ \\
    & Instrumental noise
    & Stationary \\[6pt]
\textbf{Dataset}
    & Training set
    & $5\,000$ tiles \\
    & Validation set
    & $1\,000$ tiles \\
    & Test set
    & $500$ tiles ($5\,560$ labeled sources) \\[6pt]
\textbf{UCB injections}
    & Sources per training tile
    & $1$--$5$ \\
    & Sources per validation and test tile
    & $10$--$20$ \\
    & Frequency range within tile
    & Central $84\%$ of the tile \\
    & Minimum frequency separation
    & $6.6\,\mu\mathrm{Hz}$ \\
    & Strain amplitude, $\log_{10}\mathcal{A}$
    & $\mathcal{U}[-22.5,\,-20.0]$ \\
    & Frequency derivative,
      $\log_{10}(\dot{f}/\mathrm{Hz\,s^{-1}})$
    & $-16.5$ (fixed) \\[6pt]
\textbf{MBHB injections}
    & Injection probability per tile
    & $0.5$ \\
    & Component masses, $m_1, m_2$
    & $\log\mathcal{U}[5\times10^{4},\,2.5\times10^{6}]
       \,\Msun$ ($m_2 \leq m_1$) \\
    & Luminosity distance, $D_L$
    & $\log\mathcal{U}[1,\,60]\,\mathrm{Gpc}$ \\
    & Dimensionless spins, $\chi_{1,2}$
    & $\mathcal{U}[-0.8,\,0.8]$ \\
    & Time to merger, $\tpre$
    & $[0.25,\,240]\,\mathrm{h}$ \\[6pt]
\textbf{Detector}
    & Architecture
    & \textsc{YOLO26n} \\
    & Number of parameters
    & $2.50\times10^{6}$ \\
    & Computational cost
    & $5.8\,\mathrm{GFLOPs}$ \\[6pt]
\textbf{Training}
    & Optimizer
    & AdamW \\
    & Epochs
    & $80$ \\
    & Batch size
    & $16$ \\
    & Learning rate
    & $1.67\times10^{-3}$ \\
    & Weight decay
    & $5\times10^{-4}$ \\
\noalign{\vskip 2pt}
\end{tabular}
\end{ruledtabular}
\end{table*}

\begin{table*}[tbp]
\caption{Architecture and hyperparameters of the Stage~2 \textsc{FlowHet} network.}
\label{tab:flowhet_architecture}
\renewcommand{\arraystretch}{1.04}
\begin{ruledtabular}
\begin{tabular}{ll}
\textbf{Component} & \textbf{Configuration} \\
\hline
\textbf{Input} & $4\,096\times5$ heterodyned tensor; 14 metadata features \\
\textbf{CNN encoder} & 12 dilated residual blocks, 384 channels, kernels $\{7,15,31,63\}$, initial stride 4, intermediate stride 2 \\
 & Feature-wise linear modulation (FiLM) conditioning and attention pooling \\
\textbf{Filter bank} & Complex linear projections (256 projections per channel) \\
\textbf{Shared context} & 768 features \\
\textbf{Posterior flow} & 11 output parameters, 40 rational-quadratic spline transforms, hidden width 768, 16 spline bins \\
\textbf{Sky flow} & 2 output parameters, 12 spline transforms, auxiliary loss weight $0.5$ \\
\textbf{Total parameters} & $108.8\times10^{6}$ \\
\end{tabular}
\end{ruledtabular}
\end{table*}

\begin{table*}[tbp]
\caption{Simulation priors, dataset sizes, and three-phase training schedule for Stage~2 ($\Tobs = 1\,\mathrm{yr}/12$, $\rho \geq 10$), using a log-uniform/uniform $\tpre$ mixture near merger.}
\label{tab:stage2_data}
\renewcommand{\arraystretch}{1.02}
\begin{ruledtabular}
\begin{tabular}{lll}
\textbf{Component} & \textbf{Parameter} & \textbf{Value or distribution} \\
\hline
\noalign{\vskip 4pt}
\textbf{MBHB injections}
    & Component masses, $m_1,m_2$
    & $\log\mathcal{U}[10^{5},\,5\times10^{6}]
       \,\Msun$ ($m_2 \leq m_1$) \\
    & Luminosity distance, $D_L$
    & $\log\mathcal{U}[1,\,100]\,\mathrm{Gpc}$ \\
    & Aligned spins, $\chi_{1,2}$
    & $\mathcal{U}[-1,\,1]$ \\
    & Time to merger, $\tpre$
    & $75\%\,\log\mathcal{U}[0.25,\,240]\,\mathrm{h}$ \\
    & 
    & $25\%\,\mathcal{U}[0.5,\,24]\,\mathrm{h}$ \\
    & Sky position and binary orientation
    & Isotropic \\[6pt]
\textbf{Galactic foreground}
    & Resolved UCBs
    & $0$--$40$ \\
    & Faint UCBs
    & $0$--$500$ \\
    & Generation
    & On the fly \\[6pt]
\textbf{Dataset}
    & Base training set
    & $5\times10^{6}$ samples \\
    & Validation set
    & $5\,000$ samples \\
    & Test set
    & $2\,000$ samples \\
    & Fine-tuning set
    & $4.5\times10^{5}$ samples \\[6pt]
\textbf{Training schedule}
    & Phase~1 (initial)
    & $120$ epochs, batch $192$, $\mathrm{lr}=1.5\times10^{-4}$ \\
    & Phase~2 (sky refinement)
    & $\le 50$ epochs (stop $34$), $\mathrm{lr}=1.5\times10^{-5}$ \\
    & Phase~3 (wide-$q$ fine-tuning)
    & $4$ epochs, batch $192$, $\mathrm{lr}=4\times10^{-5}$ \\
    & Phase~3 reference kernel
    & $q_{\mathrm{ref}}\!\sim\!\mathcal{U}[0.1,1]$, $\chi_{1,2,\mathrm{ref}}\!\sim\!\mathcal{U}[-0.99,0.99]$ \\
    & Phase~3 perturbation scales
    & $s \in [3.0,\,4.0]$, $s_{\phi} = 0.15$ \\
\noalign{\vskip 2pt}
\end{tabular}
\end{ruledtabular}
\end{table*}

\begin{table*}[tbp]
\caption{Simulation priors, architecture, and training settings for Stage~3 (\textsc{UCBFlow}, $785\,128$ parameters; Sec.~\ref{sec:res_stage3}).}
\label{tab:stage3_ucb}
\renewcommand{\arraystretch}{1.02}
\begin{ruledtabular}
\begin{tabular}{lll}
\textbf{Component} & \textbf{Parameter} & \textbf{Value or distribution} \\
\hline
\noalign{\vskip 4pt}
\textbf{Input window}
    & Window width, $W$
    & $128$ bins ($48.7\,\mu\mathrm{Hz}$ at $\Delta f = 380.26\,\mathrm{nHz}$) \\
    & Channels
    & Real and imaginary whitened $A, E$ ($128\times 4$) \\
    & Normalization
    & Bin noise $\sigma_0 = (2\sqrt{\Delta f})^{-1} \simeq 810.8$ \\[6pt]
\textbf{UCB injections}
    & Frequency, $f_0$
    & $\mathcal{U}[0.3,\,8.0]\,\mathrm{mHz}$ \\
    & Strain amplitude, $\log_{10}\mathcal{A}$
    & $\mathcal{U}[-22.0,\,-20.3]$ \\
    & Centering jitter, $\delta f_{\mathrm{bins}}$
    & $\mathcal{U}[-8,\,+8]$ bins ($\pm 3.04\,\mu\mathrm{Hz}$) \\
    & Frequency derivative, $\log_{10}(\dot{f}/\mathrm{Hz\,s^{-1}})$
    & $-16.5$ (fixed) \\[6pt]
\textbf{On-the-fly noise}
    & Confusion variance scaling
    & $\log\mathcal{U}[0.5,\,2.0]\times S_c(f_0)/S_n(f_0)$ \\
    & Neighbor-overlap probability
    & $0.5$ (shift $\mathcal{U}[-48,+48]$ bins, scale $10^{\mathcal{U}[-0.5,0.5]}$) \\[6pt]
\textbf{Dataset}
    & Training / validation / test splits
    & $10^{6}$ / $20\,000$ / $20\,000$ (median SNR $81$ / $79$ / $83$) \\[6pt]
\textbf{Architecture}
    & 1D CNN encoder
    & $4\!\to\!32\!\to\!64\!\to\!64\!\to\!64$ ch, kernel $5$, $3\times$ stride $2$, GELU, LayerNorm \\
    & Context / spline flow
    & $128$-dim context; $8$-transform NSF (width $128$, $8$ bins) \\[6pt]
\textbf{Training}
    & Optimizer and schedule
    & AdamW, $40$ epochs, batch $1\,024$, cosine $\mathrm{lr}=3\times10^{-4}$ \\
    & Regularization / best NLL
    & Weight decay $10^{-4}$, grad clip $5.0$; val $-8.564$ (train $-8.647$) \\
\noalign{\vskip 2pt}
\end{tabular}
\end{ruledtabular}
\end{table*}

\begin{table*}[tbp]
\caption{Uniform ($\mathcal{U}$) priors and parallel-tempered \eryn{} MCMC settings for Stage~4 in the LISA frame, with the R\o mer-delay Jacobian [Eq.~(\ref{eq:lisa_jac})].}
\label{tab:stage4_config}
\renewcommand{\arraystretch}{0.88}
\begin{ruledtabular}
\begin{tabular}{lll}
\textbf{Component} & \textbf{Parameter} & \textbf{Prior or setting} \\
\hline
\noalign{\vskip 2pt}
\textbf{MBHB priors (11D)}
    & Standard mass ratio, $q = m_2/m_1$
    & $\mathcal{U}[0.1,\,1.0]$ \\
    & Aligned component spins, $\chi_{1,2}$
    & $\mathcal{U}[-0.99,\,0.99]$ \\
    & Luminosity distance, $\log_{10}(D_L/\mathrm{Mpc})$
    & $\mathcal{U}[2.5,\,5.5]$ \\
    & Inclination \& LISA lat., $(\cos\iota,\,\sin\beta_L)$
    & $\mathcal{U}[-1,\,1]^2$ (isotropic) \\
    & LISA longitude \& phase, $(\lambda_L,\,\phi_0)$
    & $\mathcal{U}[0,\,2\pi)^2$ \\
    & LISA polarization, $\psi_L$
    & $\mathcal{U}[0,\,\pi)$ \\
    & Chirp mass, $\Mc$
    & Uniform broad box bracketing source \\
    & Coalescence time, $t_c$
    & Uniform pre-merger ($t_c > \Tobs + 0.02\ \mathrm{h}$) \\[2pt]
\textbf{Joint PSD (13D)}
    & Noise amplitudes, $(\log_{10} S_a,\,\log_{10} S_I)$
    & $\pm 1\ \mathrm{dex}$ uniform around nominal LISA \\[2pt]
\textbf{\textsc{HyperWave} (27D)}
    & Block shape, $(\alpha_{c,m},\,\delta_{c,m})$
    & $\mathcal{U}[10^{-4}, 30] \times \mathcal{U}[10^{-4}, 3\,000]$ ($4$ bands $\times\,2$ ch.) \\
    & Coords / ensemble
    & $(\ln\alpha, \ln[\delta/\alpha])$ (Jacobian $\alpha\delta$); $8\times 56$ walkers \\[2pt]
\textbf{Parallel tempering}
    & Ensemble / init.
    & $8\times 44$; $65\%$ primary, $35\%$ other modes ($50\%$ Stage~2) \\[2pt]
\textbf{Reversible moves}
    & Proposal weights
    & Fisher $40\%$, DE $30\%$, sky $15\%$, stretch $10\%$, GMM $5\%$ \\[2pt]
\textbf{Convergence}
    & Diagnostic cadence
    & Every $250$ steps (cold chain $T=1$, thin $2$) \\
    & Stopping criteria (all params)
    & $\text{post-burn-in}/\max_j \tau_j \ge 50$ and $\max_j \hat{R}_j \le 1.05$ \\
\noalign{\vskip 1pt}
\end{tabular}
\end{ruledtabular}
\end{table*}

% ============================================================================
\FloatBarrier
\section{Heterodyne SNR retention and the amortization floor}
\label{app:heterodyne}
% ============================================================================

Because the Stage-2 flow compresses $39\,421$ frequency bins into $4\,096$ non-uniformly spaced relative-binning averages, its ability to infer spins honestly from wide-spin reference waveforms depends on whether bin-averaging preserves the matched-filter SNR when the reference spins $\chi_{1,\mathrm{ref}}, \chi_{2,\mathrm{ref}}$ differ substantially from the true spins.

\begin{table}[tbp]
\centering
\caption{Relative-binning SNR retention $\rho_{\mathrm{bin}}/\rho_{\mathrm{full}}$ and median phase drift $|\Delta\phi|$ ($4\,096$ bins, $32$ test binaries) versus spin perturbation $\sigma_\chi$, with and without ridge compensation.}
\label{tab:spin_het}
\begin{ruledtabular}
\begin{tabular}{cccccc}
 & \multicolumn{2}{c}{Ridge-compensated} & & \multicolumn{2}{c}{Uncompensated} \\
\cline{2-3} \cline{5-6}
$\sigma_\chi$ & Med.\ (min) ret. & $|\Delta\phi|$ [rad] & & Med.\ (min) ret. & $|\Delta\phi|$ [rad] \\
\hline
$0.05$ & $0.9985$ ($0.978$) & $0.008$ & & $0.9981$ ($0.978$) & $0.025$ \\
$0.15$ & $0.9988$ ($0.978$) & $0.011$ & & $0.9983$ ($0.974$) & $0.062$ \\
$0.30$ & $0.9984$ ($0.977$) & $0.014$ & & $0.9952$ ($0.935$) & $0.242$ \\
$0.60$ & $0.9985$ ($0.978$) & $0.018$ & & $0.9952$ ($0.167$) & $0.209$ \\
$1.00$ & $0.9980$ ($0.978$) & $0.021$ & & $0.9873$ ($0.667$) & $0.523$ \\
\end{tabular}
\end{ruledtabular}
\end{table}

Table~\ref{tab:spin_het} tests this directly over $32$ pre-merger test binaries ($1 < \tpre < 400\ \mathrm{h}$), measuring the retained SNR fraction
\begin{equation}
\frac{\rho_{\mathrm{bin}}}{\rho_{\mathrm{full}}}
= \sqrt{\frac{\sum_{c \in \{A, E\}} \sum_{k=1}^{4096} n_k |\bar{r}_{c,k}|^{2}}
             {\sum_{c \in \{A, E\}} \sum_{j} |r_{c,j}|^{2}}},
\end{equation}
where $r_{c,j}$ is the full-resolution whitened heterodyned datum and $\bar{r}_{c,k}$ is its average over the $n_k$ bins of cell $k$. Without ridge compensation, large spin mismatches cause rapid phase wrapping within bins and severe worst-case SNR loss (Table~\ref{tab:spin_het}). With ridge compensation in $(\Mc, t_c)$, the bin-to-bin phase drift stays negligible even at $\sigma_\chi = 1.0$, retaining over $99.8\%$ of the median matched-filter SNR and making the wide-spin representation virtually lossless.

Two alternative post-processing strategies for mitigating the residual reference-echo floor were evaluated and rejected in favor of Eq.~(\ref{eq:recal}) plus Stage-4 MCMC. First, averaging posteriors across $K_{\mathrm{ref}} \in \{8, 16\}$ perturbed references degrades rank calibration because the reference jitter widens the mixture beyond the true posterior variance. Second, direct 11-dimensional importance sampling of the Stage-2 samples against the exact Whittle likelihood suffers from severe effective sample size collapse at high SNR, because even a sub-percent residual shift in $\Mc$ places most flow draws off the narrow likelihood ridge. Handing the Stage-2 posterior off to exact Stage-4 MCMC avoids both failure modes: the calibrated flow serves as a rapid early-warning posterior and unbiased MCMC proposal, while \eryn{} resolves the fine-scale likelihood geometry exactly.

\topic{Blind-search and calibration diagnostics}
Both versions of \textsc{FlowHet} used the same reference waveforms from the blind search; injected parameters were used only to evaluate performance. Table~\ref{tab:stage2_diagnostics} compares the raw posteriors on the full test set (panel~A), examines how Phase~3 coverage depends on the accuracy of the initial chirp-mass estimate (panel~B), and summarizes the blind-search accuracy, foreground invariance, and countdown statistics (panel~C).

For the mass ratio, fine-tuning improved coverage and reduced the absolute rank bias. For the chirp mass, both coverage and absolute rank bias increased. The marginal rank tests for the sky and orientation angles showed no significant departures from uniformity at the $5\%$ level in either phase. We evaluated joint sky coverage separately.

\begin{table*}[tbp]
\caption{Stage~2 blind-test diagnostics ($C_{50}$, $C_{90}$ in percent). Panel~A compares Phase~2 and Phase~3 coverage, rank bias, and KS $p$-values; panel~B isolates events with accurate initial $\Mc$; panel~C summarizes search, foreground, and countdown benchmarks.}
\label{tab:stage2_diagnostics}
\centering
\small
\setlength{\tabcolsep}{3pt}
\renewcommand{\arraystretch}{1.12}
\begin{tabular*}{\linewidth}{@{\extracolsep{\fill}}lrrrrrrrr@{}}
\hline\hline
\multicolumn{9}{@{}l}{\textbf{A. Paired blind test}
\quad $N=500$,\quad $n_{\mathrm{UCB}}=20$} \\[2pt]
& \multicolumn{4}{c}{\textbf{Phase~2} (narrow $q$)}
& \multicolumn{4}{c}{\textbf{Phase~3} (wide $q$, ridge compensation)} \\
\cline{2-5}\cline{6-9}
\textbf{Parameter}
& $C_{50}$ & $C_{90}$ & \textbf{Rank bias} & $p_{\mathrm{KS}}$
& $C_{50}$ & $C_{90}$ & \textbf{Rank bias} & $p_{\mathrm{KS}}$ \\
\hline
$\Mc$ & $36.8$ & $58.4$ & $-0.050$ & $<0.001$ & $44.8$ & $79.0$ & $-0.137$ & $<0.001$ \\
$q$ & $3.6$ & $9.6$ & $-0.212$ & $<0.001$ & $42.4$ & $86.2$ & $-0.016$ & $0.021$ \\
$\chi_1$ & $33.2$ & $64.4$ & $+0.096$ & $<0.001$ & $50.2$ & $87.4$ & $-0.074$ & $<0.001$ \\
$\chi_2$ & $44.8$ & $78.0$ & $+0.046$ & $<0.001$ & $52.8$ & $91.6$ & $-0.014$ & $0.246$ \\
$\chi_{\mathrm{eff}}$ & $24.0$ & $45.8$ & $+0.121$ & $<0.001$ & $47.4$ & $88.0$ & $-0.089$ & $<0.001$ \\
$\tpre$ & $32.0$ & $50.2$ & $-0.141$ & $<0.001$ & $44.8$ & $72.8$ & $-0.128$ & $<0.001$ \\
$\log_{10}D_L$ & $46.6$ & $88.4$ & $-0.093$ & $<0.001$ & $46.0$ & $89.2$ & $-0.110$ & $<0.001$ \\
$\cos\iota$ & $52.4$ & $89.2$ & $+0.005$ & $0.249$ & $52.6$ & $89.4$ & $+0.009$ & $0.072$ \\
$\sin\beta$ & $45.0$ & $86.0$ & $-0.009$ & $0.083$ & $45.0$ & $85.0$ & $-0.010$ & $0.142$ \\
$\lambda$ & $48.0$ & $88.0$ & $-0.008$ & $0.340$ & $46.6$ & $87.6$ & $-0.003$ & $0.515$ \\
$\psi$ & $49.8$ & $90.6$ & $-0.008$ & $0.420$ & $50.2$ & $91.2$ & $-0.014$ & $0.215$ \\
$\phi_0$ & $46.6$ & $90.8$ & $+0.002$ & $0.874$ & $47.4$ & $91.4$ & $-0.007$ & $0.673$ \\
\hline
Joint sky & $49.4$ & $84.8$ & \multicolumn{2}{c}{$A_{90}^{\mathrm{med}}=18\,127\,\mathrm{deg}^2$}
& $48.8$ & $83.8$ & \multicolumn{2}{c}{$A_{90}^{\mathrm{med}}=18\,131\,\mathrm{deg}^2$} \\
\hline
\end{tabular*}\par
\vspace{6pt}
\begin{tabular*}{\linewidth}{@{\extracolsep{\fill}}lrrr@{}}
\multicolumn{4}{@{}l}{\textbf{B. Phase~3 coverage by search accuracy}
\quad Nominal $90\%$ central intervals} \\[2pt]
\textbf{Sample} & $q$ & $\chi_{\mathrm{eff}}$ & $\tpre$ \\
\hline
All blind test events & $86.2\%$ & $88.0\%$ & $72.8\%$ \\
Relative chirp-mass error $\leq4\%$ & $88.2\%$ & $94.6\%$ & $86.3\%$ \\
\hline
\end{tabular*}\par
\vspace{6pt}
\begin{tabular*}{\linewidth}{@{\extracolsep{\fill}}llr@{}}
\multicolumn{3}{@{}l}{\textbf{C. Search accuracy and localization tests}} \\[2pt]
\textbf{Sample} & \textbf{Quantity} & \textbf{Result} \\
\hline
Blind test & Median search time & $3.5\,\mathrm{s}$ \\
& Median relative chirp-mass error & $0.31\%$ \\
& Median merger-time error & $12.4\,\mathrm{min}$ \\[3pt]
\emph{Sangria} Case~2, three epochs & Relative chirp-mass error & $0.01$--$0.10\%$ \\
30 UCBs plus confusion & Time-to-merger error & $3$--$6\,\mathrm{min}$ \\[3pt]
In-distribution test & Recalibrated $C_{90}$ across 11 parameters & $88$--$92\%$ \\[3pt]
Foreground test, 250 binaries & Median $A_{90}$ & $\sim11\,000\,\mathrm{deg}^2$ \\
0--40 unsubtracted UCBs & Variation in median $A_{90}$ & $<3\%$ \\
& Ecliptic-longitude coverage & $82$--$83\%$ \\[3pt]
Countdown, 39 binaries plus Case~2 & Median network SNR & $33$ to $1\,280$ \\
$168$ to $0.25\,\mathrm{h}$ before merger, 20 UCBs & Median $A_{90}$ & $\sim20\,000\,\mathrm{deg}^2$ \\
\hline\hline
\end{tabular*}\par
\end{table*}

\FloatBarrier

% ============================================================================
\section{Sky localization, noise modeling, and proposal design}
\label{app:sky_and_hyp}
% ============================================================================

\topic{Sky credible areas}
We use a common equal-area grid to estimate $A_{50}$ and $A_{90}$ in Stages~2 and~4. We bin the samples uniformly in ecliptic longitude $\lambda$ and $\sin\beta$. The grid dimensions and cell area are
\begin{equation}
  \begin{gathered}
    (N_\lambda,N_{\sin\beta})=(720,360),\\
    \Delta\Omega=\frac{4\pi}{N_\lambda N_{\sin\beta}}\,\mathrm{sr}
                 \simeq 0.159\,\mathrm{deg}^2 .
  \end{gathered}
  \label{eq:heron_sky_cell}
\end{equation}
We smooth the counts with a Gaussian kernel of width one cell along each grid axis, using periodic boundaries in longitude and reflecting boundaries at the poles.

We normalize the smoothed map and rank the cell probabilities $P_{(j)}$ in descending order. The area of the smallest set of cells containing at least $p$ percent of the probability is
\begin{equation}
  A_p=\Delta\Omega\,\min\left\{k:\sum_{j=1}^{k}P_{(j)}\geq p/100\right\}.
  \label{eq:heron_sky_area}
\end{equation}
The selected cells can span several disconnected sky regions.

\topic{Joint binary and noise inference}
For the generalized hyperbolic likelihood of Eq.~(\ref{eq:hyperbolic}), we sample the binary parameters jointly with a pair of noise parameters for each frequency band and channel. Table~\ref{tab:stage4_config} lists the priors and sampling settings.

We sample each pair in log coordinates and include the Jacobian to preserve the uniform priors on $\alpha$ and $\delta$. Suppressing the channel and band indices, we have
\begin{equation}
  \begin{gathered}
    u_a = \ln\alpha, \qquad u_s = \ln(\delta/\alpha),\\
    \left|\det\frac{\partial(\alpha,\delta)}
                   {\partial(u_a,u_s)}\right| = \alpha\delta .
  \end{gathered}
  \label{eq:heron_noise_coordinates}
\end{equation}

To initialize the maximum-likelihood search and Fisher proposals, we run two passes of iteratively reweighted least squares~\cite{Sasli:2026pds} with weights
\begin{equation}
  w_{c,k} =
  \frac{\hat{\alpha}_{c,m}}
       {\sqrt{\hat{\delta}_{c,m}^{\,2}+z_{c,k}}}
  \qquad (k\ \text{in band }m).
  \label{eq:heron_irls_weights}
\end{equation}
During sampling, we discard these weights and update the noise parameters by blockwise differential evolution. For the binary parameters, we use Fisher, local differential-evolution, and sky-hopping proposals. To compare Eq.~(\ref{eq:hyperbolic}) against the Gaussian Whittle likelihood without relying on unconverged Gaussian chains under severe glitches, we compute each log Bayes factor $\ln\mathcal{B}_{\mathrm{H/G}}$ by integrating all eight $(\alpha_{c,m},\delta_{c,m})$ blocks via two-dimensional quadrature over their uniform priors and taking the median over $256$ converged draws from the joint \textsc{HyperWave} posterior.

\begin{figure*}[tbp]
\centering
\includegraphics[width=0.95\textwidth]{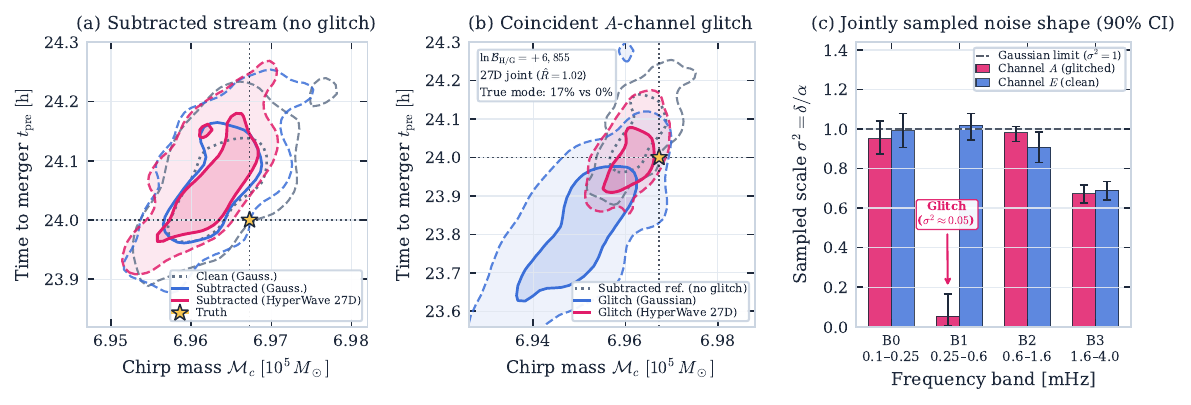}
\caption{Pre-merger inference for \emph{Sangria} Case~2. Solid and dashed contours enclose $50\%$ and $90\%$ probability. (a)~After UCB subtraction, \textsc{HyperWave} (pink) and Gaussian Whittle (blue) overlap the clean reference (grey). (b)~With a glitch in channel~$A$, the Gaussian run did not converge. (c)~Medians and central $90\%$ intervals for $\sigma^2_{c,m}=\delta_{c,m}/\alpha_{c,m}$. The largest shift occurs in band~1 of channel~$A$.}
\label{fig:app_hyperwave}
\end{figure*}

\topic{Robustness to foregrounds and glitches}
We compare \textsc{HyperWave} and Gaussian Whittle inference for \emph{Sangria} Case~2 (Table~\ref{tab:app_hyperwave}). After Stage~3 subtraction, the two likelihoods yield virtually identical posteriors in chirp mass, effective spin, and time to merger that match the clean reference without bias [Fig.~\ref{fig:app_hyperwave}(a)], while the highest frequency band detects the faint unsubtracted UCBs. Even without subtraction, \textsc{HyperWave} recovers all three parameters close to the injected values [Fig.~\ref{fig:stage4}(b,c)].

We then add a sine-Gaussian glitch to channel~$A$ of the subtracted stream. The Gaussian run fails to converge within the time limit, biases the chirp mass, merger time, and distance, and misses the injected sky mode. \textsc{HyperWave} converges cleanly across all $27$ parameters, confines the heavy tail to the affected channel and band [Fig.~\ref{fig:app_hyperwave}(c)], retains the injected sky mode, and recovers $\Mc$, $\chi_{\mathrm{eff}}$, and $\tpre$ within their $90\%$ credible intervals [Fig.~\ref{fig:app_hyperwave}(b) and Table~\ref{tab:app_hyperwave}].

\begin{table*}[tbp]
\caption{Pre-merger inference for \emph{Sangria} Case~2. The original stream contains $30$ UCBs. For $\chi_{\mathrm{eff}}$ we report the median and central $90\%$ credible interval. The maximum $\hat R$ covers all sampled parameters. The log Bayes factor compares \textsc{HyperWave} (H) with Gaussian Whittle (G).}
\label{tab:app_hyperwave}
\centering
\small
\setlength{\tabcolsep}{3pt}
\renewcommand{\arraystretch}{1.09}
\begin{tabular*}{\textwidth}{@{\extracolsep{\fill}}llcrcccrc@{}}
\hline\hline
\textbf{Stream} & \textbf{Likelihood} & \textbf{Seed} &
\textbf{Wall time} & $\max\hat R$ & $\Mc$ & $\chi_{\mathrm{eff}}$ & $\tpre$ &
$\ln\mathcal{B}_{\mathrm{H/G}}$ \\
 & & & [min] & & $[10^5\,\Msun]$ & & [h] & \\
\hline
\multicolumn{5}{@{}l}{\textit{Injected values}} &
$6.967$ & $-0.083$ & $24.00$ & \\
\hline
Subtracted & Gaussian & Search & $9.93$ & $1.010$ & $6.9627$ &
$-0.083\,[-0.120,\,-0.036]$ & $24.06$ & --- \\
 & \textsc{HyperWave} & Alert & $9.77$ & $1.032$ & $6.9625$ &
$-0.099\,[-0.132,\,-0.062]$ & $24.07$ & $+1\,074$ \\
\hline
Subtracted + glitch$^{\mathrm{a}}$ & Gaussian$^{\mathrm{b}}$ & Alert & $15.01$ & $1.199$ &
$6.9506$ & $-0.120\,[-0.189,\,-0.038]$ & $23.83$ & --- \\
 & \textsc{HyperWave} & Alert & $12.16$ & $1.019$ & $6.9614$ &
$-0.062\,[-0.111,\,-0.015]$ & $23.99$ & $+6\,855$ \\
\hline
Unsubtracted & \textsc{HyperWave} & Search & $10.53$ & $1.017$ &
$6.9674$ & $-0.069\,[-0.106,\,-0.017]$ & $24.09$ & $+873\,320$ \\
\hline\hline
\end{tabular*}
\par\smallskip
\begin{minipage}{\textwidth}
\footnotesize\raggedright
$^{\mathrm{a}}$Channel~$A$ glitch in band~1 with $f_g=0.37\,\mathrm{mHz}$, $\sigma_f=12\,\mu\mathrm{Hz}$, and $\mathrm{SNR}_g=120$.\par
$^{\mathrm{b}}$The Gaussian run reached the 15-minute limit without converging. Its $\log_{10}D_L$ estimate was offset by $-4.1\sigma$. The injected sky mode $(s,k)=(+1,0)$ contained $0\%$ of its samples and $16.7\%$ of the \textsc{HyperWave} samples.
\end{minipage}
\end{table*}

\topic{Mode folding for normalizing-flow proposals}
We train a rational-quadratic spline flow on cold-chain samples to propose independent Stage~4 moves~\cite{Sasli2026RJMCMC}. We freeze the flow before production and include the forward and reverse proposal densities in the Metropolis--Hastings acceptance probability.

\begin{figure*}[tbp]
\centering
\includegraphics[width=0.91\textwidth]{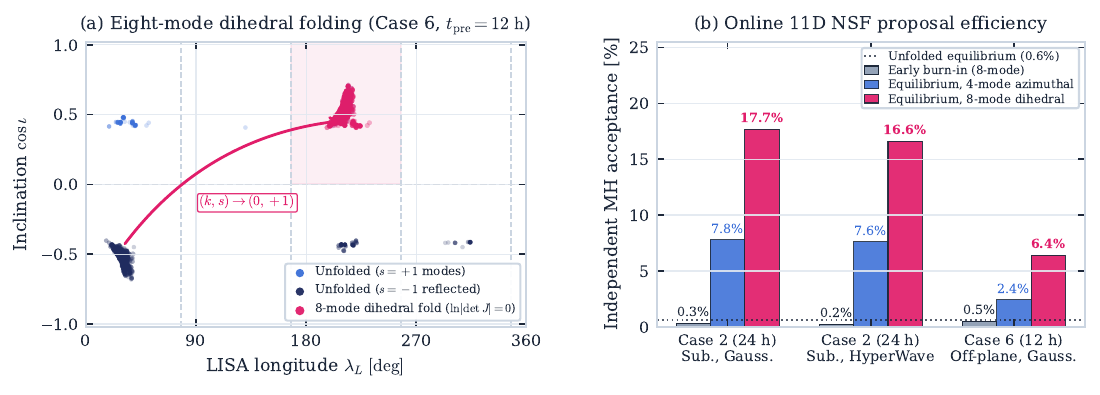}
\caption{Mode folding for the 11-dimensional binary proposal. (a)~For Case~6 at $\tpre=12\,\mathrm{h}$, folding maps the LISA-frame sky modes (blue) to a common sector (pink). The transformation has $\ln|\det J|=0$ and is reversible to machine precision when the mode label is retained. (b)~Acceptance rates for flows trained during burn-in or at equilibrium, with and without mode folding.}
\label{fig:app_flow}
\end{figure*}

A single whitening transform mixes widely separated sky modes. Folding the four azimuthal quadrants of Eq.~(\ref{eq:eight_modes}) improves acceptance but leaves two reflected solutions. We separate these by the sign of $\cos\iota$ and map all eight modes to a common sector. We retain the mode label $(k,s)$ to invert the transformation [Fig.~\ref{fig:app_flow}(a)].

Once the mode weights stabilize, folding all eight modes more than doubles the acceptance rate relative to folding only the azimuthal quadrants in all three tests [Fig.~\ref{fig:app_flow}(b)]. Training early in burn-in gives low acceptance even with full folding. For single-event alerts, the fixed proposal mixture already gives rapid convergence without training overhead (Table~\ref{tab:stage4_pe}). We therefore reserve learned proposals for longer or higher-dimensional runs.

\FloatBarrier

\bibliography{refs}

\end{document}